\documentclass[aps,prx,reprint,superscriptaddress,amsmath,amssymb,longbibliography]{revtex4-2}
\usepackage[T1]{fontenc}
\usepackage{lmodern,bm,graphicx,booktabs,microtype,braket,placeins}

\usepackage{float}
\usepackage{comment}

\usepackage{xcolor}

\usepackage[hidelinks]{hyperref}
\graphicspath{{figures/}}
\newcommand{\Om}{\Omega}
\newcommand{\W}{\mathcal W}
\newcommand{\R}{\mathcal R}
\newcommand{\OR}{\mathcal O_R}
\newcommand{\ii}{\mathrm i}
\newcommand{\BZ}{\mathrm{BZ}}
\newcommand{\dd}{\mathrm d}

\begin{document}
\title{Quantum fluctuations of spin-orbit coupling generate collective order and topological superconductivity}
\author{Adel Ali}
\author{Alexey Belyanin}
\affiliation{Department of Physics and Astronomy, Texas A\&M University, College Station, Texas 77843, USA}
\date{\today}
\begin{abstract}
We investigate electron--electron interactions mediated by quantum fluctuations of the Rashba collective spin-orbit coupling in a two-dimensional electron gas in a cavity. Vacuum fluctuations of a  spatially uniform cavity electric field generate an exactly solvable infinite-range interaction between electronic helicities. It gives rise to a helicity-ordering equilibrium phase transition which is analogous to Dicke superradiant phase transitions but not subject to the no-go theorems. Spatially structured vacuum fields permit Cooper-pair scattering and directly generate an attractive interaction through spin–orbit coupling. Both zero-center-of-mass-momentum ($Q = 0$) pairing and topological superconductivity emerge from this interaction without assuming a preexisting superconducting order parameter or an intrinsic attractive interaction. The helical phase is topologically nontrivial (class DIII) and supports counterpropagating Majorana edge modes. This is the first proposal of equilibrium cavity vacuum fluctuations time-reversed zero-momentum (\(Q=0\)) Cooper pairing and time-reversal-invariant topological superconductivity. 
\end{abstract}
\maketitle

\section{Introduction}\label{sec:intro}
The electromagnetic environment of a material can modify both its electronic spectrum and the interactions between electrons. Most approaches to cavity quantum materials exploit the coupling of a quantized electromagnetic (EM) field to charge and current. The resulting changes in hopping, current--current interactions, and collective excitations motivate proposals for cavity-mediated superconductivity and light-controlled correlated phases~\cite{Schlawin2019,Wang2021,Ali2026Chiral,Ali2026Kitaev,Ali2026Emergent,Ali2026Fermionic}.  A central challenge is to generate an attraction strong enough to produce superconductivity at a measurable temperature.

One proposed mechanism is Amperean pairing: a transverse gauge field attracts electrons moving in the same direction, favoring Cooper pairs with finite center-of-mass momentum~\cite{Schlawin2019Cavity}. Although invoked in quantum spin liquids and the cuprate pseudogap~\cite{Lee2007Amperean,Lee2014Pseudogap}, Amperean superconductivity has yet to be established unambiguously. In two dimensions, the transverse current interaction required by the cavity proposal has been shown to be suppressed in the deep-subwavelength limit under the assumptions of Ref.~\cite{Andolina2024Amperean}.

An alternative coupling mechanism arises from the electric-field dependence of spin--orbit coupling (SOC). In a two-dimensional electron gas (2DEG), broken inversion symmetry perpendicular to the plane permits Rashba SOC, which couples in-plane spin to momentum~\cite{BychkovRashba1984,Winkler2003}. A quantized perpendicular electric field modulates the Rashba coefficient even in its vacuum state, introducing a spin--momentum-dependent electron--field vertex.

Unlike the ordinary current, the Rashba operator is even under time reversal: both spin and momentum reverse. Time-reversed electrons therefore have the same helicity. Exchange of the field quanta can favor Cooper pairing at zero total momentum~\cite{BCS1957}. For pairing that is even in the fermionic Matsubara frequency, the antisymmetry of the Cooper-pair wave function under particle exchange requires spin-singlet pairing to be even under momentum inversion, $\mathbf{k}\rightarrow-\mathbf{k}$, and spin-triplet pairing to be odd under the same transformation~\cite{SigristUeda1991}. The helical triplet state stabilized by the interaction considered here is characterized by a momentum-dependent triplet $\mathbf{d}$ vector that winds around the Fermi surface while preserving time-reversal symmetry.  

Odd-parity pairing mediated by inversion-breaking fluctuations has been studied previously~\cite{KoziiFu2015,SumitaYanase2020}. In particular, polar phonons (lattice vibrations carrying an electric dipole) generate dynamical Rashba coupling in incipient ferroelectrics~\cite{Gastiasoro2022,Gastiasoro2023}. Pair spin--orbit interactions originating from the Coulomb fields of other electrons provide a related mechanism~\cite{Gindikin2025}. Earlier Rashba cavity studies found collective instabilities in the presence of a static magnetic field and nonuniform photon modes~\cite{Nataf2019}. More recent studies have demonstrated cavity-induced modifications of existing superconducting states \cite{CavityAltered2026,VacuumEnhanced2026}, including a transition from singlet to triplet pairing \cite{Yang2026}. 

Here we propose a fundamentally different mechanism in which vacuum fluctuations of an undriven cavity directly generate an attractive interaction through spin–orbit coupling. Both zero-center-of-mass-momentum ($\mathbf{Q}=0$) pairing and topological superconductivity emerge from this interaction without assuming a preexisting superconducting order parameter or an intrinsic attractive interaction. Here the spatial structure of an external EM mode determines the form of the induced interaction. Moreover, we show below that topological (helical triplet) superconductivity is favored over the trivial singlet channel one after taking into account Zeeman coupling to the magnetic field of the cavity mode.  

\begin{figure*}[t]
\centering\includegraphics[width=.94\textwidth]{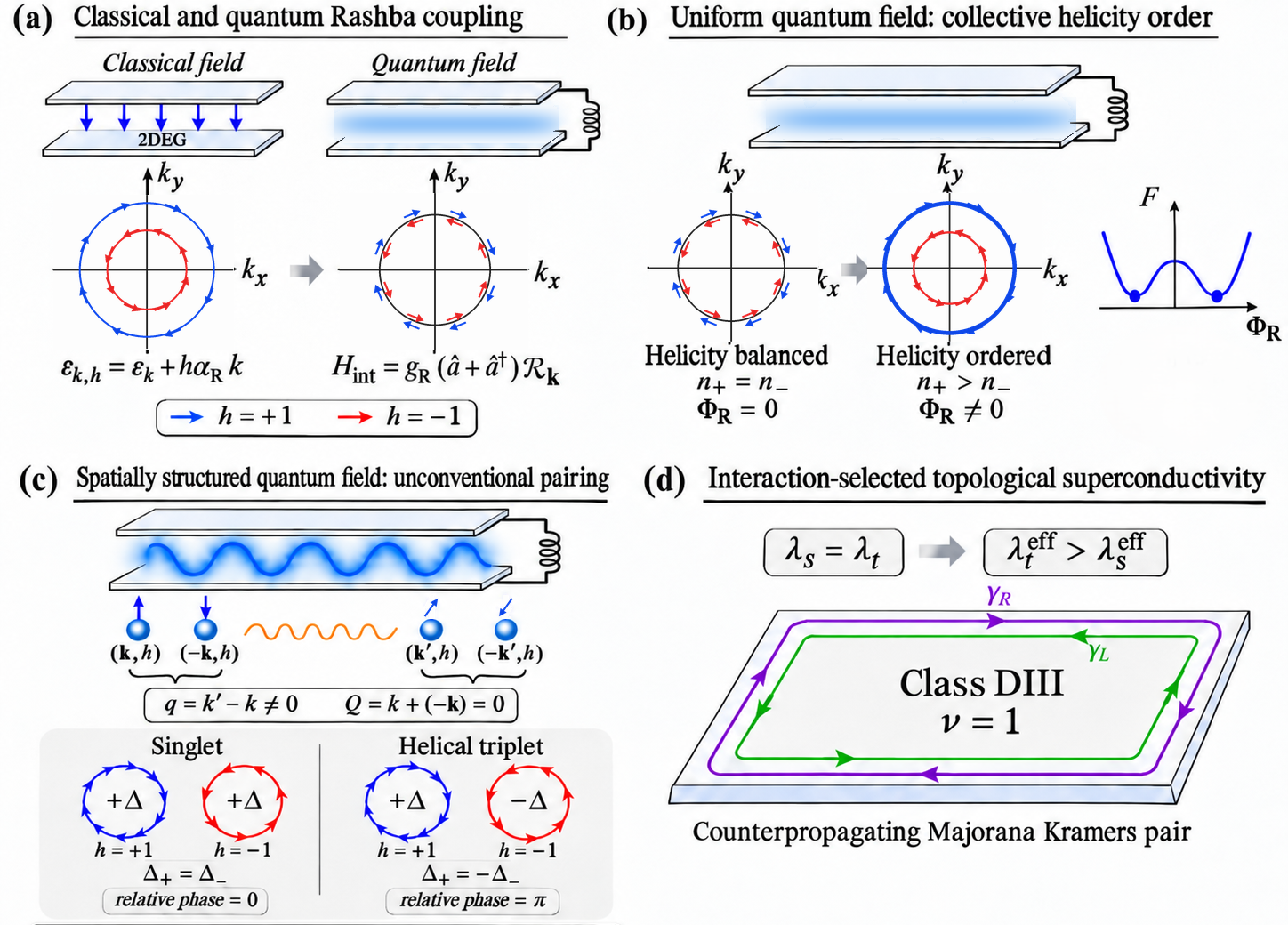}
\caption{\label{fig:mechanism} 
\textbf{Quantum Rashba coupling, collective helicity ordering,
and topological superconductivity.}
(a) Classical perpendicular electric field induces static
Rashba splitting, whereas a quantized electric field couples
dynamically to the Rashba operator even when the
average electric field is zero. Blue and red colors denote positive
($h=+1$) and negative ($h=-1$) Rashba helicities, respectively,
and arrows indicate spin
directions.
(b) Spatially uniform quantum field mediates collective
helicity interaction that can spontaneously generate unequal
helicity populations while preserving zero net spin and
momentum. The two free-energy minima represent symmetry-related
helicity-ordered states. 
(c) Spatially structured quantum field enables finite-momentum
transfer between time-reversed electron pairs in the
zero-center-of-mass-momentum Cooper channel.
Singlet and helical-triplet pairing are distinguished by equal
($\Delta_+=\Delta_-$) and opposite ($\Delta_+=-\Delta_-$) signs,
respectively, of the superconducting gap amplitudes on the
two helicity branches. The coincident helicity contours are
drawn separately for clarity.
(d) Lifting the singlet-triplet degeneracy in favor of the
helical channel can stabilize fully gapped class-DIII
topological superconducting phase with a nontrivial
$\mathbb{Z}_2$ invariant ($\nu=1$) and a Kramers pair of
counterpropagating Majorana edge modes, $\gamma_R$ and
$\gamma_L$, shown in purple and green.
All panels are schematic.}
\end{figure*}

Figure~\ref{fig:mechanism} illustrates the two physical situations and two phase transitions  studied in this work. A uniform field transfers no electronic momentum. In a spin-degenerate band it couples to a conserved Rashba observable, and eliminating the cavity mode gives an exact infinite-range helicity interaction, leading to an equilibrium phase transition between unpolarized and helicity-ordered state. Spatial variation of the field mode allows pair transfer between distinct momentum states, enabling Cooper pairing and superconductivity.

For equal momentum magnitudes, the symmetrized Rashba vertex preserves helicity and gives identical singlet and helical-triplet attractions on a circular Fermi surface. Finite radial transfer lifts this degeneracy weakly, allowing screened Coulomb repulsion and Zeeman coupling to the magnetic field of the cavity mode to determine the preferred pairing symmetry. 


Section II describes the model and main parameters controlling electron-electron interactions mediated by Rashba SOC. Section III describes the phase transition between unpolarized and helicity-ordered state and the existence of a tricritical point in the case of a spatially uniform vacuum field mode. Section IV introduces spatial variation of the field which allows momentum exchange and thus scattering between Cooper pairs of different relative momenta. Section V extends the analysis beyond linear instability regime to determine the relative stability of paired states, the superconducting pairing temperature, and the topology of helical superconductivity. In Sec.~VI, typical parameters of the cavities and 2DEG in doped semiconductor quantum wells  are used to estimate the pairing temperature. Conclusion are in Sec.~VII. Appendix contains relevant technical and numerical details: single-electron spectrum, phase boundaries, and extension to multimode cavities.


\section{Quantum Rashba Hamiltonian}\label{sec:model}

Here we describe the model and its main parameters. The electric-field susceptibility of the Rashba coefficient sets the interaction strength, while the spatial profile of the field determines which electronic states it connects.

\subsection{Electric-field susceptibility and quantization}

The microscopic origin of this susceptibility is the Pauli spin--orbit interaction, the leading spin-dependent relativistic correction to the nonrelativistic electron Hamiltonian in an electric field $\bm E$~\cite{Winkler2003}:
\begin{equation}
H_{\mathrm{SO}}=\frac{e\hbar}{4m_e^2c^2}\bm s\cdot(\bm E\times\bm p),
\label{eq:pauli}
\end{equation}
where $e>0$ is the elementary charge, $m_e$ the bare electron mass, $c$ the speed of light, $\hbar$ the reduced Planck constant, $\bm p$ the momentum operator, and $\bm s=(s_x,s_y,s_z)$ dimensionless physical-spin Pauli matrices. The sign of the effective Rashba coefficient depends on the field and coordinate convention.

In a solid, interband processes can strongly enhance the effective SOC beyond this bare relativistic coefficient. For a 2DEG the classical Rashba Hamiltonian at uniform perpendicular field $E_z$ can be expressed through Rashba  operator $\R_{\bm k}$ as 
\begin{equation}
H_R=\alpha_R(E_z)\R_{\bm k},\qquad \R_{\bm k}=k_y s_x-k_xs_y,
\end{equation}
where $\bm k$ is the in-plane wave vector and $\alpha_R$ has units of energy times length.

At a reference field $E_z^{(0)}$, let $\beta_R=\partial\alpha_R/\partial E_z|_{E_z^{(0)}}$ be the electric-field susceptibility. We retain the linear fluctuation $\delta\alpha_R=\beta_R\delta E_z$ about a spin-degenerate reference band with $\alpha_R(E_z^{(0)})=0$. Section~\ref{sec:device} discusses the other electromagnetic terms omitted from this effective Hamiltonian.

Vacuum fluctuations of a harmonic mode have finite variance despite its zero mean field~\cite{Blais2021}. For a real spatial profile $f(\bm r)$ normalized to its peak value, write $\delta\hat E_z(\bm r)=E_{\rm zpf}f(\bm r)(b+b^\dagger)$, where $E_{\rm zpf}$ is the peak root-mean-square vacuum field and $b$, $b^\dagger$ are photon annihilation and creation operators with $[b,b^\dagger]=1$. The photon energy is $\Om=\hbar\omega_c$, with $\omega_c$ the angular frequency of the cavity mode, and here we consider a single-mode cavity for simplicity, for example, an LC oscillator. Section VI gives a more general result of summation over all cavity modes in a multimode cavity, with derivation details in Appendix D. 

Hermiticity requires symmetrizing the spatially varying Rashba coefficient and momentum operator:
\begin{equation}
\hat H_R=\frac12\{\delta\alpha_R(\bm r),-\ii\partial_y s_x+\ii\partial_xs_y\},
\end{equation}
where $\{,\}$ is anticommutator. Plane-wave matrix elements at momenta $\bm k_1,\bm k_2$ are proportional to $f_{\bm k_1-\bm k_2}\R_{(\bm k_1+\bm k_2)/2}$. Thus the second-quantized model is
\begin{align}
H&=H_e+\Om b^\dagger b+(b+b^\dagger)O_f,\nonumber\\
H_e&=\sum_{\bm k}\xi_{\bm k}c_{\bm k}^\dagger c_{\bm k},\nonumber\\
O_f&=g_R\sum_{\bm k,\bm q} f_{\bm q}
 c_{\bm k+\bm q/2}^\dagger\R_{\bm k}c_{\bm k-\bm q/2},\label{eq:microscopic}\\
\xi_{\bm k}&=\hbar^2 k^2/(2m^*)-\mu,\qquad g_R=\beta_R E_{\rm zpf}.\nonumber
\end{align}
Here $c_{\bm k}=(c_{\bm k\uparrow},c_{\bm k\downarrow})^T$ is the spinor of fermion annihilation operators, $m^*$ the band effective mass, $\mu$ the chemical potential measured from the parabolic band bottom, and $\bm q$ the transferred momentum. The coefficient $g_R$ has units of energy times length. For a 2DEG  quantization area $A$ and periodic plane waves, define
\begin{equation}
f_{\bm q}=A^{-1}\int_A\dd^2r\, f(\bm r)e^{-\ii\bm q\cdot\bm r}.
\end{equation}
It is dimensionless and satisfies $f_{-\bm q}=f_{\bm q}^*$. We omit the constant photon zero-point energy. In thermodynamic expressions we set $k_B=1$, so $T$ is in energy units unless explicitly expressed in kelvin. A localized field profile breaks electronic translation symmetry; a homogeneous Cooper projection will be specified separately.

\subsection{Conserved helicity and lattice regularization}
The helicity basis diagonalizes the coupling to a uniform field and makes its conservation laws explicit.
Define $|u_{\bm k h}\rangle$ by $\R_{\bm k}|u_{\bm k h}\rangle=hk|u_{\bm k h}\rangle$, where $h=\pm1$ labels the two Rashba helicities and $k=|\bm k|$. At nonzero $k$, the spin points along or opposite to the unit vector $\hat{\bm r}_{\bm k}=(k_y,-k_x,0)/k$, perpendicular to momentum. Under the electron time-reversal operation $\mathcal T=\ii s_y\mathcal K$ ($\mathcal K$ denotes complex conjugation), $\mathcal T\R_{\bm k}\mathcal T^{-1}=\R_{-\bm k}$; the time-reversed partner at $-\bm k$ therefore has the same helicity. A uniform field profile transfers no momentum, and $[H_e,O_f]=0$ for our spin-degenerate reference band.

For one electron the exact energies are $\xi_{\bm k}+n\Om-g_R^2 k^2/\Om$, independent of $h$, with $n$ the displaced oscillator occupation. Opposite helicities displace the field oscillator in opposite directions but acquire the same energy shift. Appendix~\ref{app:one} derives the eigenstates and effective mass and examines the effect of a Zeeman spin splitting.

To study strong collective coupling without an unbounded continuum dispersion we introduce a square lattice with spacing $a$, nearest-neighbor hopping energy $t>0$, and $M$ sites. Let $\bm p=a\bm k$ be dimensionless lattice momentum (distinct from the physical momentum operator in Eq.~\eqref{eq:pauli}); throughout the lattice calculations the Brillouin zone is $[-\pi,\pi)^2$ in $\bm p$. Replacing $k_i$ by $\sin p_i/a$ gives the dimensionless lattice vertex $\R^{\rm lat}_{\bm p}=\sin p_y s_x-\sin p_xs_y$, with coupling energy $g_{\rm lat}=g_R/a$. The bare band is $\epsilon_{\bm p}=-2t(\cos p_x+\cos p_y)$, and $r_{\bm p}=\sqrt{\sin^2p_x+\sin^2p_y}$ is the magnitude of the lattice Rashba vector. The continuum effective-mass correspondence near the band bottom is $t=\hbar^2/(2m^*a^2)$; half filling of this lattice is a separate model regime, not a low-density continuum approximation.


\section{Exact collective helicity ordering}\label{sec:uniform}


All electrons coupled to a spatially uniform mode contribute to the displacement of the same field oscillator. Its energy then depends on their total weighted helicity, giving rise to a collective interaction and phase transition to a helicity-polarized state similar to the Dicke superradiant phase transition. Note that no-go theorems which plagued Dicke physics do not apply to SOC-mediated interaction. 

Note also that a spatially uniform field mode is an approximation valid when the scale of the field nonuniformity is much greater than the 2DEG sample size, for example, when the sample placed between two parallel metallic plates is far away from all plate edges.

\subsection{Occupation-resolved spectrum}

Conservation of the helicity occupations allows the field oscillator to be eliminated exactly, separating the individual energy shifts from the two-electron interaction.
Let $c_{\bm p h}$ annihilate a lattice helicity eigenstate and $n_{\bm p h}=c_{\bm p h}^\dagger c_{\bm p h}$. For an extensive uniform mode with zero-point amplitude scaling with number of sites  as $M^{-1/2}$, we write $g_{\rm lat}=g/\sqrt M$, where $g$ is a size-independent coupling energy. At fixed electron number $N_e$ the Hamiltonian is
\begin{align}
H&=H_e+\Om b^\dagger b+\frac{g}{\sqrt M}(b+b^\dagger)\OR,\label{eq:uniform_h}\\
H_e&=\sum_{\bm p,h}\epsilon_{\bm p}n_{\bm p h},\quad
\OR=\sum_{\bm p,h}h r_{\bm p}n_{\bm p h}.\nonumber
\end{align}
Every $n_{\bm p h}$ commutes with $H$, and $[H_e,\OR]=0$. The oscillator experiences a fixed force in each occupation sector. Define $J=g^2/\Om$ and the displacement transformation $U=\exp[g(b^\dagger-b)\OR/(\sqrt M\Om)]$. Since $UbU^\dagger=b-g\OR/(\sqrt M\Om)$, the transformed Hamiltonian is exactly
\begin{equation}
UHU^\dagger=H_e-\frac{J}{M}\OR^2+\Om b^\dagger b.
\label{eq:exact_collective}
\end{equation}
Writing $i=(\bm p,h)$ and $r_i=r_{\bm p}$, the induced interaction is
\begin{equation}
H_{\rm int}=-\frac{J}{M}\sum_i r_i^2 n_i-\frac{2J}{M}\sum_{i<j}h_i h_j r_i r_j n_i n_j.
\end{equation}
The second term favors equal helicities, whose spins generally point in different directions at different momenta. For an occupation configuration $\mathcal C$, define $Q_{\mathcal C}=\sum_i h_i r_i n_i$. The complete spectrum is $E_{\mathcal C,n}=\sum_i\epsilon_i n_i-JQ_{\mathcal C}^2/M+n\Om$, with $n\geq0$. The oscillator spacing is unchanged in each sector. The factor $1/M$ ensures an extensive energy for $Q_{\mathcal C}\propto M$.

The scalar dependence on $Q_{\mathcal C}$ also simplifies the ground-state search. For any eigenvalue $Q$ of $\OR$, the identity $-JQ^2/M=\min_{\Delta_R}[M\Delta_R^2/(4J)-\Delta_R Q]$ yields an exact minimization at finite $M$:
\begin{align}
E_0&=\min_{\Delta_R\in\mathbb R}\left[\frac{M\Delta_R^2}{4J}+\sum_{j=1}^{N_e}\varepsilon_{(j)}(\Delta_R)\right],\label{eq:ground}\\
\varepsilon_{\bm p h}(\Delta_R)&=\epsilon_{\bm p}-h\Delta_R r_{\bm p},\nonumber
\end{align}
where the parentheses denote the ordered one-particle levels. Both minimizations can be interchanged because each is over a product of independent variational domains. At the minimum, the auxiliary variational field $\Delta_R$ satisfies
$\Delta_R=2J\langle\OR\rangle/M$, and is therefore
proportional to the helicity order parameter.
It has units of energy and represents a self-generated
Rashba coupling.

\subsection{First-order transition and tricriticality}
Kinetic energy favors filling the lowest bare electronic levels, whereas the induced interaction rewards a large helicity imbalance. Their competition determines the equilibrium order parameter and the order of the transition.
At half filling ($N_e=M$, one electron per site on average), particle-hole symmetry fixes the thermodynamic chemical potential at the band center, zero. The Hubbard--Stratonovich transformation~\cite{Hubbard1959} replaces the square of the collective observable by an integral over an auxiliary field coupled linearly to it. Here this integral is dominated by its minimum in the thermodynamic limit, so it yields the exact free energy per site, up to a constant (Appendix~\ref{app:thermo}):
\begin{align}
&\mathcal F_R(\Delta_R;T) = \frac{\Delta_R^2}{4J}  \nonumber\\-&T\left\langle\sum_{h=\pm1}\ln\left[1+e^{-(\epsilon_{\bm p}-h\Delta_R r_{\bm p})/T}\right]\right\rangle_{\BZ} 
\label{eq:uniformfree}
\end{align}
where $\langle X\rangle_{\BZ}=\int_{[-\pi,\pi)^2}\dd^2p\,X/(2\pi)^2$ is normalized per site. A first-order transition occurs when two distinct minima at zero and nonzero order have equal free energy; the order parameter then changes discontinuously. The normal spinodal, by contrast, is the point where the disordered minimum first loses local stability, $\partial^2_{\Delta_R}\mathcal F_R(0;T)=0$. At $T=0$ the global minimum jumps at $J_{\rm tr}/t\simeq1.2195$ (converged zero-temperature quadrature), while the normal spinodal is exactly $J_{\rm loc}/t=\pi^2/8\simeq1.2337$.

\begin{figure}[t]
\centering\includegraphics[width=\columnwidth]{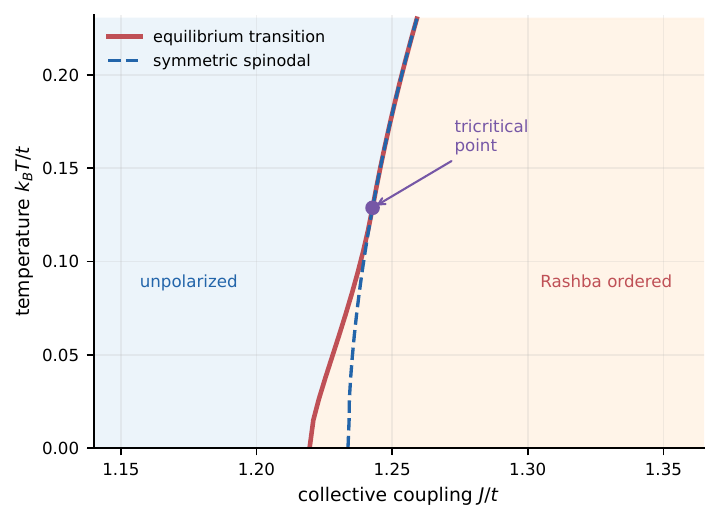}
\caption{\label{fig:collective}Collective helicity ordering in the uniform square-lattice model at half filling. Equilibrium transition and normal-state spinodal from Brillouin-zone quadrature; the marker denotes the tricritical point.}
\end{figure}

The Landau expansion (an expansion in the order parameter)~\cite{ChaikinLubensky1995} gives a tricritical point, where the first-order and continuous-transition boundaries meet, at $(T_*/t,J_*/t)\simeq(0.12873,1.24277)$, with positive sixth-order coefficient (Appendix~\ref{app:thermo}). Figure~\ref{fig:collective} shows the equilibrium boundary and normal spinodal. Between them the disordered branch is metastable.

The two ordered sectors have opposite helicity imbalances and electric-field displacements. Spontaneous symmetry breaking selects one sector in the thermodynamic limit under an infinitesimal source~\cite{Anderson1972}. The symmetry operation combines photon parity and a spin rotation by $\pi$ about $z$: $\mathcal P=e^{\ii\pi b^\dagger b}e^{-\ii\pi S_z/\hbar}$, with $S_z=(\hbar/2)\sum_{\bm p}c_{\bm p}^\dagger s_zc_{\bm p}$. Each factor reverses its corresponding coupled observable, leaving the product invariant. A symmetry-preserving finite-size Gibbs state averages over both sectors. The helicity order parameter is $P_R=\lim_{\zeta\to0^+}\lim_{M\to\infty}\langle\OR\rangle_\zeta/M$, where $-\zeta\OR$ is an infinitesimal source. Then $\Delta_R=2JP_R$ and
\begin{equation}
\langle b+b^\dagger\rangle=-\frac{2g}{\sqrt M\Om}\langle\OR\rangle.
\end{equation}
The displacement scales as $\sqrt M$, while the electric field per site remains finite. This resembles an equilibrium Dicke superradiant phase transition, characterized by a macroscopic displacement of a shared quantum field~\cite{Dicke1954,HeppLieb1973}. The electronic order here is a time-reversal-even helicity imbalance. An equilibrium displacement is distinct from coherent radiation. Because all occupations remain conserved, this reconstruction contains no intermomentum pair transfer; relaxation between isolated occupation sectors requires additional processes. The phase diagram is exact for Eq.~\eqref{eq:uniform_h}.

The conventional no-go theorem for the equilibrium Dicke
superradiant phase transition does not directly apply to the
spin--orbit coupling considered here
\cite{Rzazewski1975,BialynickiBirula1979,Nataf2010}.
Unlike conventional electric-dipole coupling, the interaction
couples the quantum electric field to the electronic spin
through its orbital motion, without an associated diamagnetic
term in the Hamiltonian. This distinction is
particularly transparent in the instantaneous rest frame of
the electron, where the electric field is seen as a magnetic field and the interaction acquires a
Zeeman-like form. Equilibrium superradiant phase transitions
driven by spin--magnon coupling have recently been demonstrated
experimentally \cite{Bamba2022,kono2025}, providing a physical
precedent for the helicity-ordering transition predicted here.

\section{Spatially structured mode(s) allow Cooper pairing}\label{sec:cooper}
Spatial variation of the field allows momentum exchange and thus scattering between Cooper pairs of different relative momenta. The finite response time of the oscillator makes the induced interaction retarded, coupling electronic configurations at different times. The homogeneous Cooper sector of this interaction conserves the total pair momentum.
We use the finite-temperature imaginary-time formalism~\cite{Matsubara1955}, in which $\tau\in[0,1/T]$ is imaginary time and the discrete energies $\nu_l=2\pi lT$ ($l\in\mathbb Z$) are bosonic Matsubara energies. For $O_f(i\nu_l)=\sqrt T\int_0^{1/T}\dd\tau\,e^{\ii\nu_l\tau}O_f(\tau)$, the harmonic oscillator can be integrated out exactly by a Gaussian integral, giving the electronic action contribution
\begin{align}
S_{\rm int}&=-\frac12\sum_l\mathcal D(i\nu_l)O_f(i\nu_l)O_f(-i\nu_l),\\
\mathcal D(i\nu_l)&=\frac{2\Om}{\Om^2+\nu_l^2}.\label{eq:action}
\end{align}
For $|\nu_l|\ll\Om$, the field responds effectively instantaneously, giving exchange $-O_f^2/\Om$. In general the electronic transfers $\bm q,\bm q'$ enter independently through $f_{\bm q}f_{\bm q'}$. The homogeneous zero-center-of-mass Cooper projection retains $\bm q'=-\bm q$. It is a natural sector for an array of translated independent modes; for a single localized mode it is a projection of the spatially inhomogeneous interaction.

For pair scattering $(\bm k',-\bm k')\to(\bm k,-\bm k)$ we define $\bm q=\bm k-\bm k'$ and $\bm K=(\bm k+\bm k')/2$. Since the two midpoint vertices have opposite signs, the negative boson-exchange prefactor multiplies $-\R_{\bm K}\otimes\R_{\bm K}$, yielding the direct interaction acting on the spin gap matrix $\hat\Delta(\bm k')$ (whose two spin indices specify the pairing amplitude of the two electrons),
\begin{align}
\mathcal V_C[\hat\Delta]&=U(\bm q,i\nu_l)\R_{\bm K}\hat\Delta(\bm k')\R_{\bm K}^{T},\nonumber\\
U(\bm q,i\nu_l)&=U_0e^{-q^2/(2q_c^2)}\frac{\Om^2}{\Om^2+\nu_l^2}.\label{eq:cooperop}
\end{align}
Here $U_0>0$ is the amplitude of a continuum interaction before the two Rashba wave-vector factors, with units energy times length to the fourth power; $q_c$ is the Gaussian momentum width. Our convention sums the full relative momentum plane with the direct Cooper interaction on a gap matrix obeying fermionic exchange antisymmetry. Including both direct and exchange scattering diagrams explicitly gives the same gap equation with the compensating pair-counting factor. In this convention the discrete direct amplitude before the two vertices is $g_R^2\mathcal D(i\nu_l)|f_{\bm q}|^2$, and the continuum potential includes the area $A$. The spin-projected attractive kernel is $-\mathcal V_C$.

\subsection{Exact equal-magnitude helicity selection rule}
Whether Rashba exchange couples opposite helicities determines whether it can fix the relative phase of their pairing amplitudes.
The midpoint vertex in the continuum satisfies
\begin{equation}
\R_{\bm K}=\frac{\R_{\bm k}+\R_{\bm k'}}{2}.
\end{equation}
For helicity eigenstates defined in Sec.~\ref{sec:model}, its matrix element is therefore
\begin{align}
\Gamma_{hh'}(\bm k,\bm k')&=\langle u_{\bm k h}|\R_{\bm K}|u_{\bm k'h'}\rangle\nonumber\\
&=\frac{hk+h'k'}{2}\langle u_{\bm k h}|u_{\bm k'h'}\rangle.\label{eq:helicity}
\end{align}
In particular,
\begin{equation}
 {\Gamma_{h,-h}(\bm k,\bm k')=0\quad\text{if }k=k'.}
\label{eq:selection}
\end{equation}
The cancellation holds at any scattering angle and for any frequency or scalar field envelope. It extends to anticommutator vertices formed from the arithmetic mean of two Hermitian operators evaluated between states of opposite, equal-magnitude eigenvalues. More general lattice or multiband vertices need not have this property.

Choose the pair basis so that $\Delta_h$ multiplies creation of $|u_{\bm k h}\rangle$ and its time-reversed partner. Time reversal relates the two matrix elements by complex conjugation, giving an attraction proportional to $|\Gamma_{hh'}|^2$. On an equal-radius shell the two helicity sectors decouple and have identical kernels. Their pairing phases are independent: equal signs give the singlet and opposite signs the helical triplet.

\subsection{Spin eigenfunctions and angular spectrum}
The spin representation of the gap identifies the two degenerate pairing structures and the angular spectrum of their attraction.
For the spin-degenerate parabolic band with $\mu>0$, define $k_F=\sqrt{2m^*\mu}/\hbar$, $v_F=\hbar k_F/m^*$, and $N_F=m^*/(2\pi\hbar^2)$, the density of states per spin and area.
At $\bm k=k_F(\cos\theta,\sin\theta)$ let $\hat{\bm r}(\theta)=(\sin\theta,-\cos\theta,0)$.
The even-frequency gap matrix has the decomposition
\begin{equation}
\hat\Delta(\bm k)=[\psi(\bm k)+\bm d(\bm k)\cdot\bm s]\ii s_y,
\end{equation}
where exchange antisymmetry requires the singlet amplitude $\psi(\bm k)$ to be even in momentum and the triplet vector $\bm d(\bm k)$ to be odd~\cite{SigristUeda1991}.
The vector $\bm d$ encodes the triplet spin structure, distinct from the spin expectation value.
The two normalized leading structures (with spin inner product $\tfrac12\mathrm{Tr}[X^\dagger Y]$) are $\hat\Delta_s=\ii s_y$ and $\hat\Delta_t(\theta)=[\hat{\bm r}(\theta)\cdot\bm s]\ii s_y$.
The first has no angular variation; the second rotates with momentum and, for a real overall gap, preserves time reversal.
Let $\varphi=\theta-\theta'$, $\bm K=(\bm k+\bm k')/2$, and $K=k_F|\cos(\varphi/2)|$.
The Pauli identities $\ii s_y(\hat{\bm n}\cdot\bm s)^T=-(\hat{\bm n}\cdot\bm s)\ii s_y$ and $(\hat{\bm n}\cdot\bm s)(\bm d\cdot\bm s)(\hat{\bm n}\cdot\bm s)=[2\hat{\bm n}(\hat{\bm n}\cdot\bm d)-\bm d]\cdot\bm s$, for a unit vector $\hat{\bm n}$, give
\begin{align}
\R_{\bm K}\hat\Delta_s\R_{\bm K}^T&=-K^2\hat\Delta_s,\nonumber\\
\R_{\bm K}\hat\Delta_t(\theta')\R_{\bm K}^T&=-K^2\hat\Delta_t(\theta).
\label{eq:spinidentities}
\end{align}
Geometrically the spin reflection about the midpoint Rashba direction maps the incoming helical vector onto the outgoing one.
The radial in-plane and out-of-plane triplet vectors instead acquire the opposite local sign.
For an arbitrary isotropic attractive interaction weight $U(q;i\nu_l)$, the two attractive channels therefore share the angular kernel
\begin{align}
\mathcal K(\varphi;i\nu_l)
&=k_F^2\cos^2(\varphi/2)U(q;i\nu_l),
\nonumber\\
q&=2k_F|\sin(\varphi/2)|.
\end{align}
The dimensionless static pairing eigenvalues $\lambda_\ell$ are defined by the angular eigenvalue equation
\begin{equation}
N_F\int_0^{2\pi}\frac{\dd\theta'}{2\pi}
\mathcal K(\theta-\theta';0)\Phi_\ell(\theta')
=\lambda_\ell\Phi_\ell(\theta),
\label{eq:angular_eigenproblem}
\end{equation}
where $\Phi_\ell(\theta)$ is the scalar angular envelope of either the singlet or helical triplet gap.
The eigenvalue $\lambda_\ell$ measures the effective attractive pairing strength in the corresponding angular channel.
Since the static circular kernel depends only on the angle difference, it is diagonal in Fourier harmonics $\Phi_\ell(\theta)=e^{\ii\ell\theta}$, with integer $\ell$.
The corresponding eigenvalues are
\begin{equation}
\lambda_\ell=N_Fk_F^2
\int_0^{2\pi}\frac{\dd\varphi}{2\pi}
U(q;0)\cos^2(\varphi/2)\cos(\ell\varphi).
\end{equation}
Both pairing structures require even envelope harmonics by exchange antisymmetry.
Note that $\ell$ labels the scalar envelope rather than the full orbital structure of the gap: the $\ell=0$ singlet is an $s$-wave state, whereas the $\ell=0$ helical triplet is a $p$-wave state because $\hat{\bm r}(\theta)$ is odd in momentum.
For a nonnegative angular kernel, the largest eigenvalue occurs at $\ell=0$, since
\begin{equation}
\lambda_0-\lambda_\ell
=N_F\int_0^{2\pi}\frac{\dd\varphi}{2\pi}
\mathcal K(\varphi;0)
[1-\cos(\ell\varphi)]\geq0.
\end{equation}
Denoting the leading singlet and helical triplet pairing eigenvalues by $\lambda_s$ and $\lambda_t$, respectively, we obtain $\lambda_s=\lambda_t=\lambda_0$.
This degeneracy follows from the Rashba spin vertex and is independent of the particular isotropic momentum-transfer profile.

As an analytically tractable example, consider a Gaussian momentum-transfer profile
$U(q;i\nu_l)=U_0e^{-q^2/(2q_c^2)}\Om^2/(\Om^2+\nu_l^2)$,
where $q_c$ characterizes the momentum width of the interaction.
The angular kernel then becomes
\begin{align}
\mathcal K(\varphi;i\nu_l)
&=U_F e^{-\kappa(1-\cos\varphi)}
\cos^2(\varphi/2)
\frac{\Om^2}{\Om^2+\nu_l^2},
\nonumber\\
U_F&=U_0 k_F^2,\qquad \kappa=k_F^2/q_c^2,
\label{eq:anglekernel}
\end{align}
where $U_F$ has units of energy times area, so that $N_FU_F$ is dimensionless.
With $I_\ell$ the modified Bessel function of the first kind, the angular integration yields
\begin{align}
\lambda_\ell
&=\frac{N_FU_F}{2}e^{-\kappa}
\left[I_\ell(\kappa)
+\frac{I_{\ell-1}(\kappa)+I_{\ell+1}(\kappa)}{2}
\right],
\label{eq:eigenvalues}\\
\lambda_s=\lambda_t=\lambda_0
&=\frac{N_FU_F}{2}e^{-\kappa}
[I_0(\kappa)+I_1(\kappa)].
\nonumber
\end{align}

\begin{figure*}[t]
\centering\includegraphics[width=.9\textwidth]{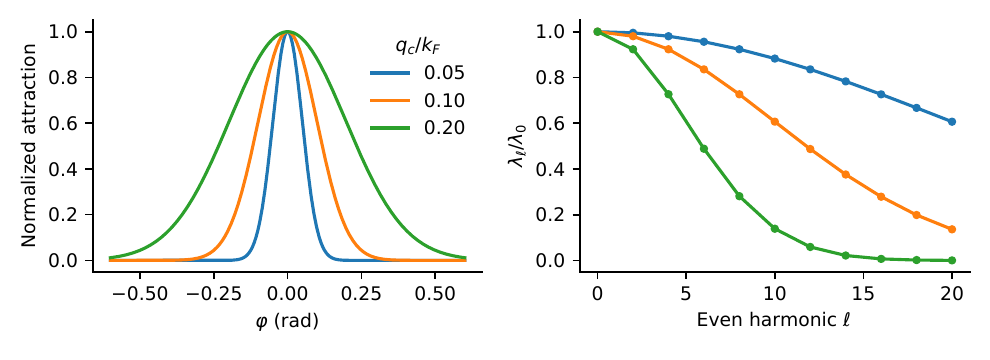}
\caption{\label{fig:cooper}Angular Cooper kernel (left) and even-envelope eigenvalues normalized to the respective leading value (right) for several Gaussian widths $q_c/k_F$. The singlet and aligned helical-triplet eigenvalues coincide exactly in the circular equal-radius projection.}
\end{figure*}

For $\kappa\gg1$, and $\ell$ at most of order $\sqrt{\kappa}$, the asymptotic result is
\begin{equation}
\lambda_\ell\simeq
\frac{N_FU_F}{\sqrt{2\pi}}\frac{q_c}{k_F}
e^{-\ell^2q_c^2/(2k_F^2)}.
\end{equation}
Many envelope harmonics therefore become nearly degenerate in the narrow-forward limit, as shown in Fig.~\ref{fig:cooper}.
Although the Rashba-mediated interaction alone favors the $\ell=0$ singlet and helical triplet structures, additional interactions may alter the relative ordering of the competing angular channels.

\subsection{Zeeman coupling selects  helical superconductivity}
\label{sec:em_helical}

The exact degeneracy between the singlet and helical-triplet
channels raises the question of whether the electromagnetic
environment itself can preferentially stabilize topological
superconductivity. Changing the spatial profile of the
perpendicular electric field alone cannot lift this degeneracy,
since the equal-magnitude helicity selection rule is independent
of the scalar mode envelope. However, taking into account electron Zeeman coupling to the  magnetic component of an electromagnetic
mode lifts the degeneracy and makes the triplet state the ground state of the system.

Consider a 2DEG sample in a cavity made of two metallic plates, without any inductance attached to it, so that both electric and magnetic fields are localized between the plates; see Fig.~4. It is convenient to describe both fields with a vector potential. Since subwavelength separation between the plates strongly favors out of plane z-polarization of the electric field, the quantized vector potential is also along $z$, 
\begin{equation}
\hat{\bm A}(\bm r)
=
A_{\rm zpf}f(\bm r)(a+a^\dagger)\hat{\bm z},
\end{equation}
where $\bm r=(x,y)$ and $f(\bm r)$ is a real spatial mode
profile. The corresponding electromagnetic fields are
\begin{align}
\hat{\bm E}(\bm r)
&=
\ii\omega_c A_{\rm zpf}f(\bm r)
(a-a^\dagger)\hat{\bm z},
\\
\hat{\bm B}(\bm r)
&=
A_{\rm zpf}
[\nabla f(\bm r)\times\hat{\bm z}]
(a+a^\dagger).
\end{align}

\begin{figure}
    \centering
    \includegraphics[width=0.99\linewidth]{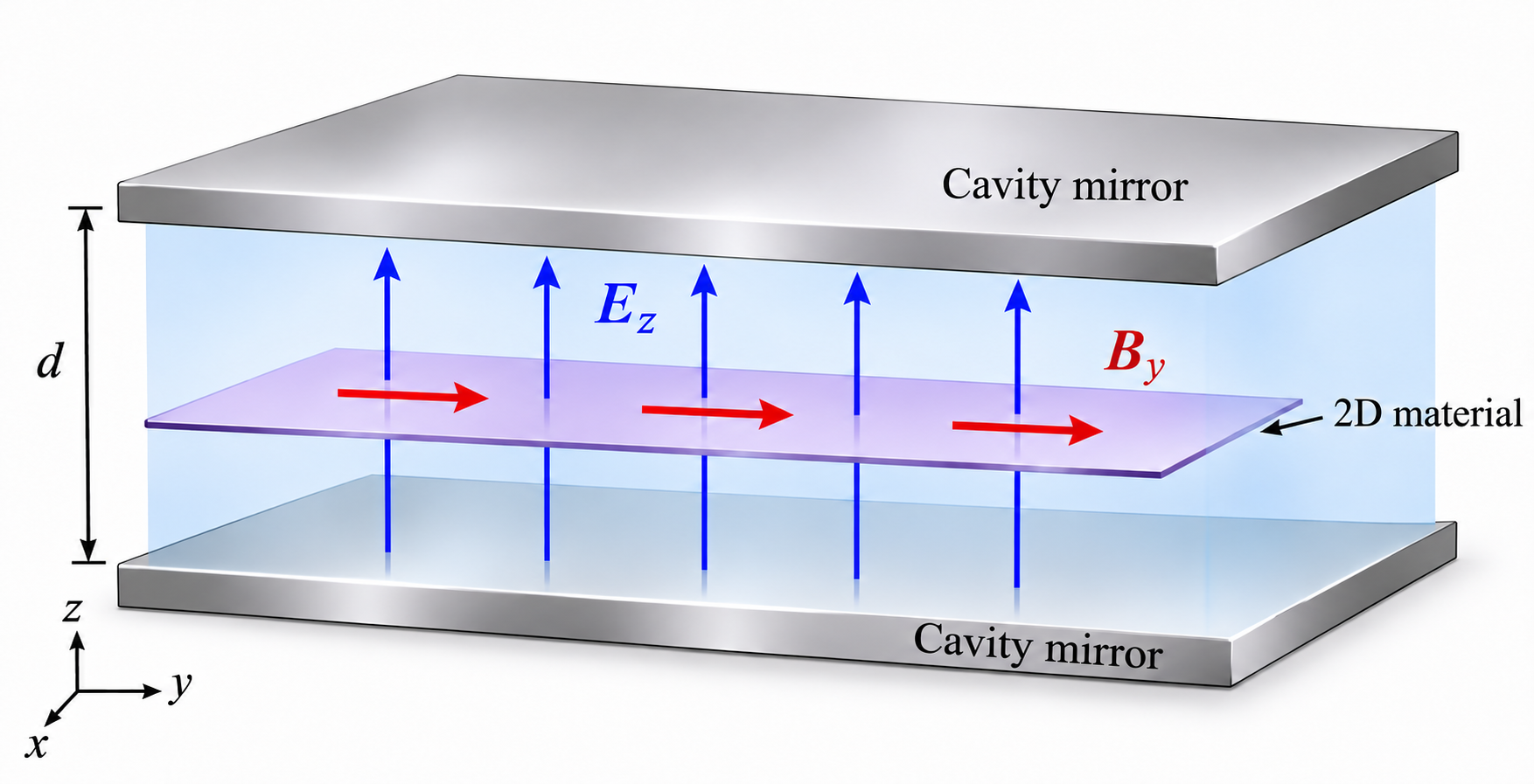}
\caption{
 Schematic of the 2DEG between two metal planes of a cavity.  Subwavelength separation between the planes favors z-polarization of the electric field and an in-plane magnetic field. }
    \label{fig:vector1}
\end{figure}

This configuration, as shown in Fig ~\ref{fig:vector1}, produces a perpendicular electric field and an
in-plane magnetic field. In contrast to LC circuit resonators, the frequencies of the EM cavity  modes here are determined by the lateral spacial structure of the mode (roughly, number of half-wavelengths along lateral x and y directions). In all these configurations, 
however, the perpendicular electric field couples to the 
electrons through the electric-field dependence of the 
Rashba SOC.

In the two-dimensional limit,
the latter has no orbital magnetic effect but retains its
Zeeman coupling to the electron spin.
The spin-dependent electron--photon Hamiltonian is
\begin{equation}
H_{\rm int}
=
\sum_i
\left[
\frac{\eta}{2}
\{\hat E_z(\bm r_i),\R_i\}
+
\mu_s\hat{\bm B}(\bm r_i)\cdot\bm s_i
\right],
\end{equation}
where $\eta=\partial\alpha_R/\partial E_z$ and
$\mu_s=g_s\mu_B/2$. Using the Rashba convention
$\R_{\bm k}=k_y s_x-k_x s_y$, and introducing
$\bm q=\bm k-\bm k'$ and
$\bm K=(\bm k+\bm k')/2$, the electric and magnetic
vertices become
\begin{align}
\Gamma_E(\bm k,\bm k')
=
g_E f_{\bm q}\R_{\bm K}, \quad
\Gamma_B(\bm k,\bm k')
=
\ii g_B f_{\bm q}\R_{\bm q},
\end{align}
where $g_E=\eta\omega_c A_{\rm zpf}$ and
$g_B=\mu_s A_{\rm zpf}$. The two vertices couple to
conjugate quadratures of the electromagnetic oscillator. For scattering between equal-magnitude momenta,
\begin{equation}
\bm K\cdot\bm q
=
\frac{k^2-k'^2}{2}=0.
\end{equation}
Consequently, the spin axes associated with the electric
and magnetic vertices are orthogonal, and
\begin{equation}
\{\Gamma_E,\Gamma_B\}=0.
\end{equation}
The corresponding helicity matrix elements satisfy
\begin{align}
\left|\Gamma^E_{hh'}(\bm k,\bm k')\right|^2
&=
g_E^2|f_{\bm q}|^2K^2\delta_{h,h'},
\\
\left|\Gamma^B_{hh'}(\bm k,\bm k')\right|^2
&=
g_B^2|f_{\bm q}|^2q^2\delta_{h,-h'}.
\end{align}
We therefore obtain complementary helicity selection rules,
\begin{equation}
{
\Gamma^E_{h,-h}=0,
\qquad
\Gamma^B_{h,h}=0.
}
\label{eq:complementary_selection}
\end{equation}
The electric vertex exclusively preserves helicity, whereas
the magnetic vertex exclusively reverses it.

The two vertices also possess opposite electronic
time-reversal parities,
\begin{equation}
\mathcal T\R_{\bm k}\mathcal T^{-1}
=\R_{-\bm k},
\qquad
\mathcal T\bm s\mathcal T^{-1}=-\bm s,
\end{equation}
where the first relation denotes the time-reversal-even
Rashba coupling. Their exchange contributions therefore
enter the time-reversed Cooper channel with opposite signs.
In the momentum-diagonal, equal-radius projection, the
attractive-kernel convention gives
\begin{equation}
\mathcal K_{\rm EM}
=
\begin{pmatrix}
W_E & -W_B\\
-W_B & W_E
\end{pmatrix},
\label{eq:em_helicity_kernel}
\end{equation}
where
\begin{align}
W_E(\bm q,\ii\nu_l)
&=
\frac{2\Omega_c g_E^2
|f_{\bm q}|^2K^2}
{\nu_l^2+\Omega_c^2},
\\
W_B(\bm q,\ii\nu_l)
&=
\frac{2\Omega_c g_B^2
|f_{\bm q}|^2q^2}
{\nu_l^2+\Omega_c^2},
\end{align}
and $\Omega_c=\hbar\omega_c$. The mixed electric--magnetic
propagator is odd in transferred Matsubara frequency.
Its contribution vanishes within the intrahelicity
Cooper-pair projection because one vertex preserves
helicity while the other reverses it.

The symmetric and antisymmetric helicity combinations
correspond to singlet and helical-triplet pairing,
respectively. Their pairing kernels are
\begin{equation}
{
\mathcal K_s=W_E-W_B,
\qquad
\mathcal K_t=W_E+W_B.
}
\label{eq:em_pairing_channels}
\end{equation}
Hence,
\begin{equation}
{
\mathcal K_t-\mathcal K_s
=
\frac{4\Omega_c g_B^2|f_{\bm q}|^2q^2}
{\nu_l^2+\Omega_c^2}
\geq 0.
}
\label{eq:em_helical_selection}
\end{equation}
The magnetic contribution simultaneously suppresses singlet
pairing and enhances helical-triplet pairing. For isotropic
nonnegative static exchange kernels, the helical state
\begin{equation}
\hat\Delta_t(\bm k)
=
\frac{\Delta_t}{k_F}\R_{\bm k}\ii s_y
\end{equation}
saturates the upper bound on the angular pairing eigenvalue,
\begin{equation}
\lambda_{\max}
=
N_F\int_0^{2\pi}\frac{d\varphi}{2\pi}
\left[W_E(\varphi)+W_B(\varphi)\right].
\end{equation}
Thus, within this projection, the helical state is a leading
pairing instability rather than merely an attractive
subleading channel.

The relative strength of the magnetic and electric
contributions is controlled by
\begin{equation}
\frac{W_B}{W_E}
=
\left(\frac{2\mu_s}{\eta\omega_c}\right)^2
\tan^2\frac{\varphi}{2},
\end{equation}
where $\varphi$ is the scattering angle on the Fermi surface.


Introducing the dimensionless coupling constants
\begin{equation}
\lambda_{E,B}
=
N_F\int_0^{2\pi}
\frac{d\varphi}{2\pi}W_{E,B}(\varphi),
\end{equation}
the singlet and helical-triplet pairing eigenvalues
are given by
\begin{equation}
\lambda_s=\lambda_E-\lambda_B,
\qquad
\lambda_t=\lambda_E+\lambda_B.
\end{equation}
Consequently, any finite magnetic exchange lifts
the degeneracy of the electric-interaction pairing
channels in favor of the helical-triplet state,
with an eigenvalue splitting
$\lambda_t-\lambda_s=2\lambda_B$.
The magnetic interaction need not be comparable
in strength to the electric interaction to select
the helical pairing symmetry.

For the fundamental vertical branch of a
parallel-plate cavity,
$\omega_{\bm q}=cq/\sqrt{\epsilon_r}$.
In the forward-scattering regime, $q\ll k_F$,
the relative magnetic contribution reduces to
\begin{equation}
\frac{\lambda_B}{\lambda_E}
\simeq
\frac{\epsilon_r\mu_s^2}
{\eta^2c^2k_F^2}.
\label{eq:magnetic_relative_strength}
\end{equation}

Although small, this contribution selects the
helical state from the degenerate pairing
channels of the purely electric interaction.
The relative splitting increases at lower carrier
densities and for larger electronic $g$ factors.

The magnetic field need not originate from the
same electromagnetic mode as the electric field.
An independently engineered magnetic mode
providing the same projected spin interaction
allows $\lambda_B$ to be controlled separately
from $\lambda_E$.
In particular, in the presence of additional
pairing interactions with eigenvalues
$\lambda_s^{(0)}$ and $\lambda_t^{(0)}$,
the helical instability becomes dominant when
\begin{equation}
2\lambda_B>
\lambda_s^{(0)}-\lambda_t^{(0)}.
\end{equation}
This provides a mechanism for electromagnetic
control of superconducting pairing symmetry
and, under the appropriate topological and
thermodynamic conditions, for inducing a
transition between trivial and topological
superconducting phases.

\subsection{Screened Coulomb channel selectivity}
Another mechanism which favors helical pairing is the Coulomb interaction. 
Short-range repulsion penalizes the constant singlet more strongly than 
the odd-parity triplet, whose relative wave function vanishes at 
coincident positions~\cite{KoziiFu2015}. A gated 2DEG provides a simple 
estimate of this difference.
For a 2D band at distance $d_g$ from an ideal metallic gate, image 
charges reduce the long-range Coulomb interaction. Electronic density 
fluctuations screen it further. The random-phase approximation (RPA) 
sums repeated density-response contributions~\cite{Stern1967}, giving
\begin{align}
V_0(q)&=\frac{e^2(1-e^{-2qd_g})}{2\epsilon_0\epsilon_r q},
\quad V_{\rm scr}(q)=\frac{V_0(q)}{1+2N_F V_0(q)},\nonumber\\
u_\ell^C&=N_F\int_0^{2\pi}\frac{\dd\varphi}{2\pi}
V_{\rm scr}(2k_F|\sin(\varphi/2)|)\cos(\ell\varphi).
\label{eq:coulomb}
\end{align}
Here $\epsilon_0$ is the vacuum permittivity, $\epsilon_r$ is the 
relative dielectric permittivity, $N_F$ is the density of states per 
spin per unit area at the Fermi energy, and $u_\ell^C$ is the 
dimensionless screened Coulomb coupling in the angular-momentum 
channel $\ell$. The 2D static Lindhard polarizability, which measures 
the density response of the noninteracting gas, is $2N_F$ for transfers 
$q\leq2k_F$ at zero temperature~\cite{Stern1967}. 

In the circular spin-degenerate projection, the dimensionless Coulomb 
couplings in the constant singlet and helical-triplet channels are 
$u_s^C=u_0^C$ and $u_t^C=u_1^C$, respectively. A contact repulsion 
has $u_1^C=0$, whereas nearly perfect forward repulsion gives 
$u_1^C\simeq u_0^C$. In a static angular model with common radial and 
energy cutoffs, the helical channel is preferred over the constant 
singlet when
\begin{equation}
u_s^C-u_t^C>\lambda_s-\lambda_t.
\label{eq:criterion}
\end{equation}
Here $\lambda_s$ and $\lambda_t$ are the dimensionless pairing 
eigenvalues of the electromagnetic interaction before including 
Coulomb repulsion. A positive net attraction, $\lambda_t-u_t^C>0$, 
is also required for helical pairing. The criterion assumes common 
projections and static screening.

For $m^*=0.05m_e$, chemical potential $\mu=20$ meV measured from 
the band minimum, $\epsilon_r=12$, and $d_g=30$ nm, angular quadrature 
gives $u_s^C=0.23679$, $u_t^C=0.05077$, and a ratio 
$u_t^C/u_s^C=0.2144$. In the radial patch below we choose repulsive 
energies $U_s,U_t$ using this ratio only; their absolute magnitudes 
are model parameters. The single-gate electrostatics may differ 
from that of a two-electrode resonator. Magnetic vacuum fluctuations and screened Coulomb
repulsion act cooperatively to favor the helical-triplet
state over the constant singlet. Unlike the magnetic
exchange, however, the Coulomb interaction does not
provide an attractive contribution to the helical channel
in this screened Coulomb model; its role is to suppress
the competing singlet more strongly. 

In a symmetric parallel-plate geometry, EM mode 
compression simultaneously enhances the cavity-induced
Rashba interaction and suppresses the ordinary Coulomb
repulsion. In the limit $k_Fd\ll1$, the Rashba pairing
eigenvalue scales as $d^{-1}$, whereas the Coulomb
contributions to the constant singlet and helical-triplet
channels scale as $d$ and $d^3$, respectively.
Consequently, the ratio of the cavity-induced Rashba
attraction to the helical-triplet Coulomb penalty
increases as $d^{-4}$
(Appendix~\ref{app:realspace_TM}).
This provides an additional mechanism for preferentially
stabilizing helical pairing under strong EM mode 
compression.


\section{Superconducting stability and topology}\label{sec:pair}
The attractive eigenvalues determine the leading linear instability. However, the resulting gap magnitudes and the relative stability of the paired states depend on the nonlinear free energy and the energy range of the interaction. Here we focus on the dispersive regime, establish the thermodynamic stability of the helical state within the reduced two-channel model, and determine its topology. The effects of retardation are examined in Appendix~\ref{app:pairing}.

\subsection{Superconducting pairing scales}
Forward-focused scattering connects nearby momenta and restricts the range of electronic energies entering the gap equation. A local region (patch) of the Fermi surface captures this dependence through the dispersion normal to the surface.
In the dispersive regime, $\Om\gg\max\{T,|\Delta_{\rm sc}|,\hbar v_Fq_c\}$ for a single mode, the exchange is effectively instantaneous, where $q_c$ denotes the characteristic momentum-transfer width and $\Delta_{\rm sc}$ is the superconducting gap amplitude. The projected mean-field gap equation~\cite{BCS1957,Tinkham1996}, with midpoint spin factors evaluated at $k_F$ to leading order in $q_c/k_F$, is
\begin{align}
\Delta_{\rm sc}(\bm k)&=\int\frac{\dd^2k'}{(2\pi)^2}V_{\rm att}(\bm k-\bm k')\frac{\Delta_{\rm sc}(\bm k')}{2E_{\bm k'}}\tanh\frac{E_{\bm k'}}{2T},\nonumber\\
E_{\bm k'}&=\sqrt{\xi_{\bm k'}^2+|\Delta_{\rm sc}(\bm k')|^2},\quad V_{\rm att}(\bm q)=k_F^2U(q;0).
\end{align}
At a Fermi-surface point, we can write $\bm q=q_\perp\hat{\bm n}+q_\parallel\hat{\bm t}$ in local normal and tangent directions. For $q_c\ll k_F$, $\xi_{\bm k+\bm q}\simeq\hbar v_Fq_\perp$. Within a constant-amplitude patch approximation, we replace the gap envelope by its local value within the transfer region. For an arbitrary nonnegative forward-focused interaction, define
\begin{align}
\W&\equiv\int\frac{\dd^2q}{(2\pi)^2}V_{\rm att}(\bm q),\label{eq:weight}\\
p(\xi)&=\frac{1}{\W}\int\frac{\dd^2q}{(2\pi)^2}V_{\rm att}(\bm q)
\delta(\xi-\hbar v_Fq_\perp),\nonumber\\
E_q&=\hbar v_Fq_c=2\mu q_c/k_F.\label{eq:patch}
\end{align}
The integrated attraction $\W$ has units of energy, and $p(\xi)$ is normalized to unity. The reduced gap equation is
\begin{equation}
1=\W\int_{-\infty}^{\infty}\dd\xi\,p(\xi)\frac{\tanh(E_\xi/2T)}{2E_\xi},\quad E_\xi=\sqrt{\xi^2+|\Delta_{\rm sc}|^2}.
\label{eq:static}
\end{equation}
Both leading channels obey this equation for the electric Rashba interaction after neglecting the small radial correction in Eq.~\eqref{eq:radialsplit}. The limit $\Delta_{\rm sc}\to0$ defines the pair-formation temperature $T_{\rm pair}$ within the reduced model; macroscopic phase coherence is a separate question (Sec.~\ref{sec:device}).

For a narrow energy distribution with $E_q\ll T_{\rm pair}$, $p(\xi)$ can be approximated by a delta function, giving
\begin{equation}
T_{\rm pair}=\W/4,\qquad \Delta_{\rm sc}(0)=\W/2.
\end{equation}
For weak attraction and a smooth radial distribution with $p(0)>0$, the logarithmic asymptote takes the Bardeen--Cooper--Schrieffer (BCS) form
\begin{equation}
T_{\rm pair}\simeq C_p E_q e^{-1/\lambda_{\rm patch}},\qquad
\lambda_{\rm patch}=\W p(0),
\end{equation}
where the dimensionless prefactor $C_p$ depends on the shape of the radial distribution and the convention for $E_q$. For a circular parabolic band, $\lambda_{\rm patch}$ agrees with the angular eigenvalue $\lambda_0$ to leading order in the narrow-width limit for the same normalized potential. Appendix~\ref{app:pairing} gives the explicit Gaussian result and illustrates the crossover from an exponentially small BCS scale~\cite{BCS1957} to a scale linear in the integrated attraction~\cite{Rademaker2016}.

The limit $q_c\to0$ at fixed $\W$ is singular, since the peak interaction must diverge as the momentum-transfer region shrinks. It differs from the normalized uniform mode of Sec.~\ref{sec:uniform}, in which occupations are conserved. Section~\ref{sec:device} relates $\W$ to electromagnetic confinement and the momentum distribution of the interaction.

At fixed static electric attraction and without Coulomb repulsion, the projected retarded equations yield a pairing temperature no larger than the instantaneous result: finite-frequency exchange reduces the attractive kernel, and the normal self-energy further reduces pairing when the normal-state frequency renormalization satisfies $Z_n^{(N)}\geq1$. Appendix~\ref{app:pairing} gives the corresponding eigenvalue bound and numerical results. These results concern the projected approximation and do not establish a general bound in the presence of repulsive interactions. The bare-vertex retarded calculation is not quantitatively controlled at the illustrative strong-coupling parameters (Appendix~\ref{app:pairing}).

\subsection{Thermodynamic stability of helical pairing}
A difference in linear pairing eigenvalues alone leaves open the possibility of a mixed state below the instability. The relative phase between singlet and triplet amplitudes must therefore enter the free-energy comparison.
In the reduced radial model, the real or complex amplitudes $\psi$ and $d$ (the latter denotes the triplet amplitude in this subsection, not the distance between the plates) multiply $\hat\Delta_s$ and $\hat\Delta_t$, respectively. Approximating the projected interactions by a common normalized radial distribution $p(\xi)$, define
\begin{align}
g_s&=\W_E-\W_B-U_s,\nonumber\\
g_t&=\W_E+\W_B-U_t,
\end{align}
Here $\W_E$ and $\W_B$ are the integrated electric and magnetic pairing weights,
\begin{equation}
\W_{E,B}=\int\frac{\dd^2q}{(2\pi)^2}V_{E,B}(\bm q),
\end{equation}
where $V_{E,B}$ are the continuum-normalized static electric and magnetic kernels of Eq.~\eqref{eq:em_pairing_channels} in the patch, including the respective spin factors. Thus $\W_E=\W$ for the electric interaction in Eq.~\eqref{eq:weight}. The parameters $U_s$ and $U_t$ are the reduced Coulomb repulsions obtained by projecting onto the two pairing channels. These quantities and $g_s,g_t$ have units of energy. The magnetic weight denotes the net magnetic interaction retained in the model, not necessarily an enhancement due to cavity compression (Appendix~\ref{app:multimode_TM}). We assume $g_s,g_t>0$; these are reduced attractive energies and not the collective coupling $g$ of Sec.~\ref{sec:uniform}. The two helicity gaps are $\Delta_h=\psi+hd$. The normalized two-channel free-energy difference is
\begin{align}
\delta\mathcal F_{\rm patch}=&\frac{|\psi|^2}{g_s}+\frac{|d|^2}{g_t}\nonumber\\&-T\sum_{h=\pm1}\int\dd\xi\,p(\xi)\ln\frac{\cosh(E_{\xi h}/2T)}{\cosh(|\xi|/2T)},\nonumber\\E_{\xi h}=&\sqrt{\xi^2+|\psi+hd|^2}.
\label{eq:staticF}
\end{align}
This energy is per normalized patch. Its pure-channel steady-state equations are Eq.~\eqref{eq:static} with $\W$ replaced by $g_s$ or $g_t$. In the zero-width, zero-temperature limit the condensation energy is $-g_a/4$ at gap $g_a/2$ ($a=s,t$).

At fixed $S=|\psi|^2+|d|^2$, the squared helicity gaps are $S\pm2\mathrm{Re}(\psi^*d)$. The function $f_\xi(x)=\ln\cosh[\sqrt{\xi^2+x}/(2T)]$ is concave in $x\geq0$: its derivative is $\tanh y/(4T\sqrt{\xi^2+x})$, where $y=\sqrt{\xi^2+x}/(2T)$, and the ratio $\tanh y/y$ decreases for $y>0$. Jensen's inequality then gives
\begin{equation}
f_\xi(|\psi+d|^2)+f_\xi(|\psi-d|^2)\leq 2f_\xi(S).
\end{equation}
If $g_t>g_s>0$, the interaction cost obeys $|\psi|^2/g_s+|d|^2/g_t\geq S/g_t$. Both inequalities are saturated by the pure helical configuration $\psi=0$, $|d|^2=S$. Minimizing over $S$ proves that whenever the paired minimum exists, the pure helical state is the global minimum within this two-channel static functional. If $g_s=g_t$, the full degenerate manifold at its optimal $S$ satisfies $\mathrm{Re}(\psi^*d)=0$; the pure singlet and pure helical states are two members of this family. A generic mixed complex state in the family need not preserve time reversal. The theorem concerns the two retained homogeneous pairing channels; other angular harmonics and particle--hole orders remain outside its scope.

In particular, neglecting the radial correction, the condition for the pure helical minimum is
\begin{equation}
g_t-g_s=2\W_B+U_s-U_t>0.
\end{equation}
This connects the thermodynamic selection theorem directly to the magnetic and Coulomb channel selectivity of Sec.~\ref{sec:cooper}. In the absence of Coulomb repulsion, a positive magnetic weight suffices to select the helical state, provided both reduced channels remain attractive. If the neglected radial preference for singlet pairing is appreciable, its contribution to $g_s-g_t$ must also be overcome. The common radial distribution is an additional approximation when the electric, magnetic, and Coulomb interactions have different momentum profiles. Illustrative numerical results are given in Appendix~\ref{app:pairing}.

\subsection{Topology of the helical superconducting state}
\label{sec:topo}
The topological character of the pure helical state follows directly from its Bogoliubov--de Gennes (BdG) Hamiltonian. For the spin-degenerate parabolic band, the helical gap with real amplitude $\Delta_t$ can be continued away from the Fermi surface as
\begin{align}
\hat\Delta_t(\bm k)&=\frac{\Delta_t}{k_F}\R_{\bm k}\ii s_y\nonumber\\
&=\frac{\Delta_t}{k_F}
\begin{pmatrix}
-k_y-\ii k_x&0\\
0&k_y-\ii k_x
\end{pmatrix}.
\end{align}
This continuation provides a fully gapped representative of the helical pairing state. In the Nambu basis $(c_{\bm k\uparrow},c_{\bm k\downarrow},c^\dagger_{-\bm k\uparrow},c^\dagger_{-\bm k\downarrow})^T$, the BdG Hamiltonian is
\begin{equation}
\mathcal H_{\rm BdG}(\bm k)=
\begin{pmatrix}
\xi_{\bm k}s_0&\hat\Delta_t(\bm k)\\
\hat\Delta_t^\dagger(\bm k)&-\xi_{\bm k}s_0
\end{pmatrix},
\label{eq:helical_bdg}
\end{equation}
where $s_0$ is the spin identity matrix. The Hamiltonian has time-reversal symmetry with $\mathcal T_{\rm BdG}^2=-1$ and particle-hole symmetry with $\mathcal C_{\rm BdG}^2=+1$, placing it in symmetry class DIII. Its excitation energy is
\begin{equation}
E_{\bm k}=\sqrt{\xi_{\bm k}^2+\Delta_t^2k^2/k_F^2},
\end{equation}
which is nonzero for $\mu>0$ and $\Delta_t\neq0$.

The two spin sectors have opposite chiral $p$-wave gaps. For $\mu>0$, the corresponding BdG vectors wrap the Bloch sphere once with opposite orientations: the normal dispersion changes sign between $k=0$ and $k\to\infty$, while the in-plane components wind once around the Fermi surface. Consequently, the spin-block Chern numbers obey $C_\uparrow=-C_\downarrow=\pm1$, and the DIII invariant is~\cite{QiHughesZhang2010}
\begin{equation}
\nu_{\rm DIII}=C_\uparrow\bmod 2=1.
\label{eq:helical_invariant}
\end{equation}
The state therefore supports a Kramers pair of counterpropagating Majorana boundary modes~\cite{SatoFujimoto2009}. The magnetic interaction or screened Coulomb repulsion can thus select a topologically nontrivial state from the degenerate singlet and helical channels generated by the electric Rashba interaction, under the stability conditions established above.

\section{Electromagnetic confinement and superconducting pairing scales}
\label{sec:device}

We now relate the strength, momentum distribution of the electromagnetic
interaction and the confinement
of the perpendicular electric field and estimate the
superconducting pairing temperature.

\subsection{Estimate of the superconducting pairing temperature}
\label{sec:Tc_estimate}

We estimate the superconducting pairing temperature for a
2DEG placed at the midplane between
two parallel conducting mirrors separated by a distance $d$, as shown in Fig.~4. The derivation details are in Appendix D. 
In the dispersive limit, summation over the electromagnetic
modes and subtraction of the free-space contribution yield
the electric interaction kernel
\begin{equation}
U_R(q)=
\frac{\beta_R^2 k_F^2}{\epsilon_0\epsilon_r}
\frac{q}{e^{qd}-1},
\label{eq:multimode_Rashba}
\end{equation}
where
\begin{equation}
\beta_R=\frac{\partial\alpha_R}{\partial E_z},
\qquad
\chi_R=k_F\beta_R,
\end{equation}
and $\epsilon_r$ is the relative permittivity of the
homogeneous dielectric between the mirrors.
In the long-wavelength limit, the interaction approaches
\begin{equation}
U_R(0)=
\frac{\beta_R^2 k_F^2}
{\epsilon_0\epsilon_r d}.
\end{equation}
Reducing the mirror separation increases the interaction
strength and broadens its momentum distribution, with a
characteristic momentum scale $q_{\rm cav}\sim d^{-1}$. The derivation details can be found in Appendix 4.

Projection onto the helical pairing channel yields the
dimensionless coupling
\begin{align}
\lambda_t
&=
N_F\int_0^{2\pi}\frac{d\theta}{2\pi}
U_R\left(2k_F\left|\sin\frac{\theta}{2}\right|\right)
\cos^2\frac{\theta}{2}
\nonumber\\
&=
\frac{N_F\beta_R^2k_F^2}
{\epsilon_0\epsilon_r d}
\mathcal F(k_Fd),
\label{eq:multimode_lambda}
\end{align}
where $N_F=m^*/(2\pi\hbar^2)$ is the density of states
per spin for a parabolic band and
\begin{equation}
\mathcal F(x)=
\frac{2}{\pi}\int_0^{\pi/2}dt\,
\frac{2x\sin t}{e^{2x\sin t}-1}\cos^2t.
\label{eq:multimode_angular}
\end{equation}
The integration includes all momentum transfers between
states on the Fermi surface, $0\leq q\leq 2k_F$.
Here we retain the electric contribution to the pairing
strength, while the magnetic interaction and screened
Coulomb repulsion discussed above can select the helical
channel.

The corresponding weak-coupling BCS pairing temperature is
\begin{equation}
k_BT_{\rm pair}^{\rm BCS}
=
1.134\Omega_*
\exp\left[
-\frac{\epsilon_0\epsilon_r d}
{N_F\beta_R^2k_F^2\mathcal F(k_Fd)}
\right],
\label{eq:Tc_multimode_BCS}
\end{equation}
where $\Omega_*$ is the effective pairing energy cutoff.
In the strongly confined limit, $k_Fd\ll1$,
$\mathcal F(k_Fd)\rightarrow 1/2$, and
Eq.~\eqref{eq:Tc_multimode_BCS} reduces to
\begin{equation}
k_BT_{\rm pair}^{\rm BCS}
=
1.134\Omega_*
\exp\left[
-\frac{4\pi\hbar^2\epsilon_0\epsilon_r d}
{m^*\beta_R^2k_F^2}
\right].
\label{eq:Tc_strong_confinement}
\end{equation}
The pairing strength is thus enhanced in materials combining
a large electric-field Rashba response, a large density of
states, and weak dielectric screening.

InAs nanosheets provide a promising material platform owing
to their strong electrically tunable Rashba interaction.
Measurements on dual-gated InAs nanosheets at a carrier
density of $n_{2D}\simeq1.34\times10^{12}~{\rm cm}^{-2}$
yielded a Rashba response coefficient of
$\beta_R=51.93~e\,{\rm nm}^2$~\cite{Fan2022InAs}.
Using this value, together with a representative effective
mass $m^*=0.023m_e$ and assuming a single spin-degenerate
parabolic band, gives
\begin{align}
k_F&=\sqrt{2\pi n_{2D}}\simeq0.290~{\rm nm}^{-1},
\nonumber\\
\chi_R&\simeq15.07~{\rm eV/(V/nm)},
\nonumber\\
N_F&\simeq0.0480~{\rm eV}^{-1}{\rm nm}^{-2}.
\end{align}

Taking $\epsilon_r=12$, $d=10$ nm, and an illustrative
pairing energy cutoff $\Omega_*=10$ meV assuming a THz cavity, numerical
evaluation of Eq.~\eqref{eq:multimode_angular} gives
$\mathcal F(k_Fd)\simeq0.168$ and $\lambda_t\simeq0.276$.
The corresponding pairing temperature is
\begin{equation}
T_{\rm pair}^{\rm BCS}\simeq3.53~{\rm K}.
\label{eq:Tc_numerical}
\end{equation}
Reducing the mirror separation to $9$ nm increases the
pairing temperature to approximately $6.65$ K, whereas
increasing it to $12$ nm reduces the pairing temperature
to approximately $0.81$ K. These estimates illustrate
the sensitivity of superconducting pairing to the geometric
confinement of the perpendicular electric field.

As discussed in Ref.~\cite{Andolina2024}, strong
electromagnetic confinement leads predominantly to
quasistatic electric fields rather than an enhancement
of the transverse vector potential. While this limits
current-mediated Amperean pairing, the Rashba interaction
couples directly to the physical perpendicular electric
field. Quasistatic electric confinement can therefore
provide a route to enhancing Rashba-mediated pairing,
provided that the corresponding electric response survives
screening and the microscopic instantaneous contributions
to the interaction are consistently included.

Alternative material platforms include few-layer InSe,
which exhibits strongly tunable Rashba spin-orbit
coupling~\cite{Shcherbakov2021InSe}, and oxide
heterostructures based on SrTiO$_3$ and KTaO$_3$.
The latter combine strong spin-orbit coupling with
multiorbital electronic bands and intrinsic interfacial
superconductivity~\cite{Liu2021KTaO3}. In such systems,
the cavity-mediated Rashba interaction may enhance an
existing superconducting instability or favor a competing
helical pairing state.

\subsection{Experimental consequences}

The dependence of the pairing interaction on electric-field
confinement, Rashba susceptibility, and momentum-transfer
width provides several experimentally accessible control
parameters. Changing the electromagnetic confinement
modifies the pairing strength, while changing the magnetic
spectral weight and gate screening controls the relative
stability of the singlet and helical-triplet channels.

A particularly interesting possibility is to engineer
the electric and magnetic components independently.
The electric field generates the pairing interaction,
whereas the magnetic field can select its spin and
momentum structure. This separates the control of the
pairing strength from that of the superconducting symmetry
and provides a possible route to transitions between
trivial and topological superconducting phases.

Spatially resolved spectroscopy can probe the pairing gap
and its dependence on the electromagnetic field profile,
while superfluid stiffness measurements can establish
macroscopic phase coherence. In an extended, fully gapped
helical superconducting state, a Kramers pair of Majorana
edge modes provides a further signature of the nontrivial
class-DIII topology.

\subsection{Relation to Amperean superconductivity}

The distinction between the present mechanism and the
Amperean mechanism of Ref.~\cite{Schlawin2019} can be
understood directly from the electronic operators
coupled to the electromagnetic field.

For Amperean pairing, the microscopic coupling is
\begin{equation}
H_{jA}
=
-\int d^2r\,
\bm j(\bm r)\cdot\bm A_\parallel(\bm r).
\end{equation}

Elimination of the transverse electromagnetic field
generates an interaction of the form
\begin{equation}
V_{\mathrm{Amp}}
\propto
-j_{1,i}D_{ij}^{A}j_{2,j},
\end{equation}
where $D_{ij}^{A}$ is the vector-potential propagator.

The electronic current is odd under time reversal,
\begin{equation}
\mathcal T\bm j\mathcal T^{-1}=-\bm j.
\end{equation}
The interaction therefore favors electronic configurations
carrying approximately parallel currents, leading to the
finite-center-of-mass-momentum pairing characteristic
of the Amperean mechanism. Moreover, this makes the critical temperature linear rather than exponential in the interaction strength as one can only pair electrons  in very small patch on the Fermi surface. The pairing through SOC fluctuations does not suffer from the same drawback and can be used in the conventional BCS paradigm. 

As demonstrated in Ref.~\cite{Andolina2024}, the dominant
electromagnetic response of deep-subwavelength
nanoplasmonic cavities is described by the scalar
electrostatic Green's function rather than by an
enhanced magnetostatic vector response. Consequently,
the field confinement in such cavities cannot be used directly
to enhance the transverse current-current interaction.

For the present mechanism, the microscopic coupling
instead has the form
\begin{equation}
H_R=
\beta_R\int d^2r\,
E_z(\bm r)\mathcal R(\bm r).
\end{equation}

Both electronic momentum and spin change sign
under time reversal,
\begin{equation}
\mathcal T\mathcal R\mathcal T^{-1}
=
\mathcal R.
\end{equation}
The Rashba polarization is therefore time-reversal-even and generates an attractive contribution in the
zero-center-of-mass Cooper channel.

More importantly, the coupling remains operative when
the electric field is predominantly electrostatic,
\begin{equation}
E_z\simeq-\partial_z\phi.
\end{equation}

The scalar electromagnetic response then mediates an
interaction between the spin-dependent polarization
charges associated with the Rashba operator.

Thus, the quasistatic character of strongly confined
electric fields, which limits the enhancement of
Amperean superconductivity, is compatible with and
favorable to the Rashba-mediated interaction considered
here.

This distinction is expressed quantitatively by
\begin{equation}
 {
\begin{aligned}
\delta U_R(q,0)
&=
\frac{\beta_R^2q}{\epsilon(e^{qd}-1)},
\\
\delta U_B^{\mathrm{TM}}(q,0)
&=0.
\end{aligned}
}
\label{eq:app_TM_main_result}
\end{equation}

Under strong compression, the electric Rashba correction
increases as $d^{-1}$ at fixed nonzero momentum, whereas
the corresponding static TM magnetic correction vanishes.

The mechanism therefore exploits the electric response
that becomes dominant in the quasistatic regime rather
than requiring an enhancement of the magnetostatic
response.

\section{Conclusion}\label{sec:conclusion}

We have investigated electron-electron interactions
mediated by quantum fluctuations of Rashba spin-orbit
coupling in a two-dimensional electron gas.
The spatial structure of the electromagnetic field
determines the nature of the resulting electronic
correlations. For a spatially uniform mode, conservation
of the helicity occupations allows the EM oscillator to be
eliminated exactly, yielding an infinite-range interaction
between electronic helicities. The resulting effective
lattice model exhibits spontaneous helicity ordering
without breaking time-reversal symmetry, with a phase
diagram containing first-order and continuous phase
transitions separated by a tricritical point.

Spatially structured electromagnetic fields enable
scattering between time-reversed electron pairs with
zero center-of-mass momentum, providing an attractive
Cooper interaction without requiring preexisting
superconductivity. The exact equal-magnitude helicity
selection rule of the Rashba vertex produces degenerate
singlet and helical-triplet pairing channels on a circular
Fermi surface. Zeeman coupling to magnetic fluctuations
and screened Coulomb repulsion can lift this degeneracy
in favor of helical pairing. Within the reduced
two-channel model, we establish the conditions under
which the pure helical state minimizes the nonlinear
free energy. This state realizes a fully gapped
time-reversal-invariant topological superconductor
in class DIII, supporting a Kramers pair of
counterpropagating Majorana edge modes.

An important feature of the proposed mechanism is its
compatibility with deep-subwavelength electromagnetic
confinement. Unlike current-mediated Amperean pairing
\cite{Schlawin2019,Andolina2024}, the Rashba interaction
couples directly to the perpendicular electric field
and remains operative in the quasistatic regime.
The complete TM mode summation and Greens-function
analysis demonstrate that reducing the mirror separation
enhances the boundary-induced electric Rashba interaction,
whereas the corresponding static TM magnetic correction
vanishes for ideal parallel conducting mirrors.
Independent engineering of the electric and magnetic
responses may therefore provide control over both
the pairing strength and the superconducting state  symmetry.

Promising material platforms include semiconductor
quantum wells with electrically tunable Rashba coupling,
bilayer graphene interfaced with transition-metal
dichalcogenides, and oxide-based two-dimensional electron
gases. The numerical exampe above was given for InAs quantum wells. In addition, bilayer graphene coupled to
WSe$_2$ or encapsulated by WS$_2$ exhibits enhanced
proximity-induced spin--orbit coupling and electrical
tunability, making these heterostructures attractive
candidates for engineering a large electric-field
susceptibility of the Rashba interaction
\cite{GmitraFabian2017,Afzal2018,Wang2019BLGSOC}.
Their atomically thin geometry is also favorable
for strong perpendicular electric-field confinement.

Oxide interfaces based on SrTiO$_3$ (STO) and
KTaO$_3$ (KTO) represent another promising class
of materials because of their strong spin--orbit
response and proximity to ferroelectric instabilities.
Electric-field control of Rashba coupling has been
demonstrated at LaAlO$_3$/SrTiO$_3$ interfaces
\cite{Caviglia2010}, while dynamical Rashba coupling
to soft polar phonons provides a possible mechanism
for superconductivity in incipient ferroelectrics
\cite{Gastiasoro2022,Gastiasoro2023}.
Superconducting KTaO$_3$(111) interfaces
\cite{Liu2021KTO,Liu2023KTO} provide an opportunity
to investigate cavity-induced enhancement of existing
superconductivity and possible changes in its pairing
symmetry. Coupling to confined phonon-polariton modes
may provide an additional route to enhancing the
electric interaction.

The pairing-temperature estimates demonstrate the
importance of the electric-field susceptibility of
the Rashba coefficient, electromagnetic confinement,
and the momentum distribution of the induced interaction.

Extensions to multivalley and multiorbital materials
will also be necessary to establish the pairing symmetry
and topology in these candidate platforms.
The present results identify quantum fluctuations of
spin--orbit coupling as a route toward electromagnetic
control of collective electronic order and
time-reversal-invariant topological superconductivity.

Moreover, the proposed mechanism may contribute to pairing
in existing superconductors even in the absence of an
external cavity. Polar phonons, structural fluctuations,
and collective charge excitations can generate quantum
fluctuations of the local electric field and thereby mediate
spin--orbit-dependent electronic interactions. Multilayer cuprates are particularly intriguing in this
context, given the experimental observations of metallic
outer layers, antisymmetric interlayer plasmons, and hidden
spin--momentum locking
\cite{Jeong2026,Nakata2025,Gotlieb2018}.

\appendix

\section{One-electron spectrum and noncommuting Zeeman coupling}\label{app:one}

The one-electron spectrum isolates the vacuum-induced mass correction and the effect of a spin splitting that breaks helicity conservation.
For a uniform field, define $G_{\bm k}=g_Rk$ and $B_{\bm k h}=b+hG_{\bm k}/\Om$. The fixed-momentum Hamiltonian is $\xi_{\bm k}+\Om B_{\bm k h}^\dagger B_{\bm k h}-G_{\bm k}^2/\Om$. With $D(z)=\exp(zb^\dagger-z^*b)$, the eigenstates are $|u_{\bm k h}\rangle D(-hG_{\bm k}/\Om)|n\rangle$. The vacuum-dressed continuum dispersion has inverse effective mass $1/m_{\rm eff}=1/m^*-2g_R^2/(\hbar^2\Om)$. Positive curvature requires $g_R^2/\Om<\hbar^2/(2m^*)$; if this inequality is reversed the unregularized continuum is unbounded from below. The lattice regularization avoids this pathology.

\begin{figure*}[t]
\centering\includegraphics[width=.85\textwidth]{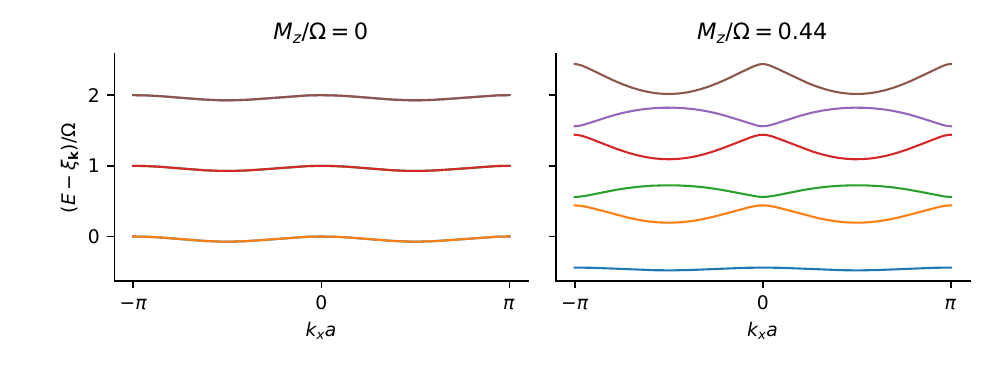}
\caption{\label{fig:rabi}Six lowest one-electron Rabi eigenenergies after subtracting the bare band dispersion, for $G_{\bm k}/\Om=0.27|\sin(k_xa)|$ at $k_y=0$ and 24 photon-number states. At zero Zeeman energy the displaced ladders are degenerate; at nonzero Zeeman energy the spin-photon mixing resolves the degeneracy. Energies and momenta are dimensionless.}
\end{figure*}

The preceding solution is exact because the coupled spin component is conserved. To examine the nonconserved case, we add a physical Zeeman energy $M_zs_z$, which breaks time reversal symmetry. A spin rotation at fixed $\bm k$ yields the quantum Rabi model, with the Hamiltonian of a two-level system coupled linearly to a harmonic oscillator~\cite{Braak2011}, $H_{\bm k}-\xi_{\bm k}=\Om b^\dagger b+M_zs_z+G_{\bm k}(b+b^\dagger)s_x$. Its parity $s_z(-1)^{b^\dagger b}$ is conserved even though helicity is not. For $G_{\bm k}\ll|\Om\pm2M_z|$, the two zero-photon-connected levels are
\begin{equation}
E_{\pm,0}=\xi_{\bm k}\pm M_z-\frac{G_{\bm k}^2}{\Om\mp2M_z}+O(G_{\bm k}^4).
\end{equation}
The common shift is $-G_{\bm k}^2\Om/(\Om^2-4M_z^2)$ and the renormalized Zeeman coefficient is $M_z[1-2G_{\bm k}^2/(\Om^2-4M_z^2)]$, half the full splitting. Near $2M_z=\Om$ the states $|+,0\rangle$ and $|-,1\rangle$ anticross with leading splitting $2G_{\bm k}$. The superconducting problem in the main text has $M_z=0$. Figure~\ref{fig:rabi} illustrates both cases.

\section{Exact thermodynamic saddle and tricritical coefficients}\label{app:thermo}
Conservation of $\OR$ permits a scalar integral representation of the partition function and an analytic normal-state instability criterion.
For an eigenvalue $Q$ of $\OR$, the identity
\begin{equation}
e^{JQ^2/(MT)}=\sqrt{\frac{M}{4\pi JT}}\int_{-\infty}^{\infty}\dd\Delta_R\,e^{-M\Delta_R^2/(4JT)+\Delta_R Q/T}
\end{equation}
can be applied directly to the partition function because $[H_e,\OR]=0$. At half filling the lattice transformation $\bm p\mapsto\bm p+(\pi,\pi)$ together with $h\mapsto-h$ pairs opposite energies, so the grand-canonical saddle at zero chemical potential gives the thermodynamic fixed-density free energy per site. The oscillator partition factor is independent of $Q$. For $M\to\infty$ the extensive exponent makes the dominant scalar saddle exact.

Let $n_F(x)=[1+e^{x/T}]^{-1}$. Expanding Eq.~\eqref{eq:uniformfree} as $\mathcal F_R(\Delta_R)-\mathcal F_R(0)=a_2\Delta_R^2+a_4\Delta_R^4+a_6\Delta_R^6+\cdots$ gives
\begin{align}
a_2&=1/(4J)+\langle r_{\bm p}^2 n_F'(\epsilon_{\bm p})\rangle_{\BZ},\nonumber\\
a_4&=\tfrac1{12}\langle r_{\bm p}^4 n_F'''(\epsilon_{\bm p})\rangle_{\BZ},\nonumber\\
a_6&=\tfrac1{360}\langle r_{\bm p}^6 n_F^{(5)}(\epsilon_{\bm p})\rangle_{\BZ}.
\end{align}
At $T=0$, $n_F'(\epsilon)\to-\delta(\epsilon)$. For fixed $p_x$ the two roots of $\cos p_y=-\cos p_x$ have $|\sin p_y|=|\sin p_x|$ and $r_{\bm p}^2=2\sin^2p_x$. Integrating the delta function over $p_y$ yields $2|\sin p_x|/t$. The remaining integral is $2/(\pi^2t)$, since $\int_{-\pi}^{\pi}|\sin p_x|\dd p_x=4$. Thus $J_{\rm loc}=\pi^2 t/8$; the vertex weight cancels the van Hove divergence, the logarithmic density-of-states singularity associated with saddle points of the bare square-lattice dispersion. Solving $a_2=a_4=0$ by quadrature gives $T_*/t=0.1287308$, $J_*/t=1.2427652$, and $a_6t^5=9.38\times10^{-4}>0$ on a $600\times600$ offset mesh. The first-order boundary is located by minimizing $\Delta_R^2/[4(\mathcal F_{\rm el}(0)-\mathcal F_{\rm el}(\Delta_R))]$ over nonzero $\Delta_R$ with positive denominator, where $\mathcal F_{\rm el}$ denotes the electronic logarithmic term in Eq.~\eqref{eq:uniformfree}, and comparing against the zero-amplitude limit. Figure~\ref{fig:collective} uses finite-temperature quadrature. At zero temperature, meshes of $600^2$, $1200^2$, and $1800^2$ yield $J_{\rm tr}/t=1.219455$, $1.219489$, and $1.219494$, respectively.


\section{Radial reduction and retarded pairing theory}\label{app:pairing}

In this Appendix section we focus on one explicit spatial structure of the field, a Gaussian, and study the consequence. The radial reduction, illustrative static and retarded pairing calculations, and a diagnostic of the bare-vertex approximation are given. The numerical examples retain electric Rashba exchange and, where specified, a phenomenological Coulomb repulsion; they do not include magnetic exchange. Their parameters are independent of the cavity normalization in Sec.~\ref{sec:device}.

\subsection{Gaussian radial reduction and static pairing scales}
For the Gaussian interaction $V_{\rm att}(q)=U_Fe^{-q^2/(2q_c^2)}$, the definitions in Sec.~\ref{sec:pair} give
\begin{align}
\W&=\frac{U_Fq_c^2}{2\pi},\nonumber\\
p(\xi)&=\frac{e^{-\xi^2/(2E_q^2)}}{\sqrt{2\pi}E_q},\qquad E_q=\hbar v_Fq_c.
\end{align}
For comparison, the circular momentum cutoff $V_{\rm att}(q)=U_F\Theta(q_{\max}-q)$ used in Sec.~\ref{sec:device} gives $\W=U_Fq_{\max}^2/(4\pi)$ and
\begin{equation}
p(\xi)=\frac{2}{\pi E_q}\sqrt{1-\frac{\xi^2}{E_q^2}}\,\Theta(E_q-|\xi|),
\end{equation}
where the expression is understood as zero for $|\xi|>E_q$ and $E_q=\hbar v_Fq_{\max}$. These distributions use the linearized radial dispersion and the constant-envelope patch approximation.

\begin{figure*}[t]
\centering\includegraphics[width=.9\textwidth]{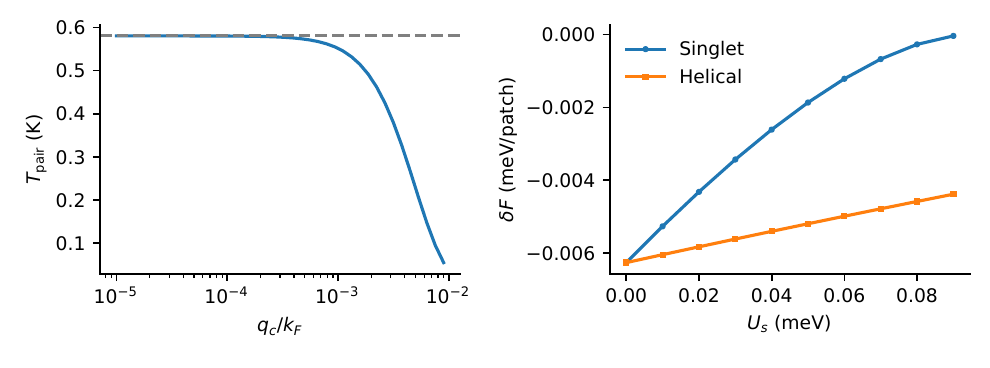}
\caption{\label{fig:pairing}Reduced pairing calculations. Left: instantaneous pair-formation scale at fixed $\W=0.20$ meV and $\mu=20$ meV; dashed line is $\W/4$ expressed in Kelvin. Right: normal-subtracted nonlinear retarded stationary energies as a function of illustrative $U_s$, with $U_t/U_s=0.2144$, $E_q=0.020$ meV, $\Om=0.20$ meV, $T=0.010$ meV and $E_c=2$ meV.}
\end{figure*}

The static pure-channel free energy is Eq.~\eqref{eq:staticF} with one amplitude zero. Differentiation with respect to its real magnitude gives $2\Delta/g_\ell-\Delta\int\dd\xi\,p(\xi)\tanh(E_\xi/2T)/E_\xi=0$. For the Gaussian profile, the linear radial equation is $1=\lambda_{\rm patch}\int_0^\infty\dd y\,e^{-y^2/2}\tanh(E_q y/2T)/y$. At $y=0$ the integrand is assigned its limit $E_q/(2T)$. For $T/E_q\ll1$, comparison with a sharp cutoff at $y=1$ gives a cutoff shift $\int_0^\infty[ e^{-y^2/2}-\Theta(1-y)]\dd y/y=(\ln2-\gamma_E)/2$, where $\Theta$ is the step function. Together with the standard logarithmic thermal factor $2e^{\gamma_E}/\pi$, this yields
\begin{align}
T_{\rm pair}&\simeq\frac{2\sqrt2 e^{\gamma_E/2}}{\pi}E_q e^{-1/\lambda_{\rm patch}},\nonumber\\
\lambda_{\rm patch}&=\frac{\W}{\sqrt{2\pi}E_q},\label{eq:bcs}
\end{align}
where $\gamma_E$ is the Euler--Mascheroni constant and the prefactor is about $1.20$. The left panel of Fig.~\ref{fig:pairing} illustrates the crossover to the forward-focused pairing scale.

For the Gaussian reduced model with $\W_B=0$, we choose $\W=0.20$ meV and $E_q=0.020$ meV independently of the cavity normalization (corresponding to $\mu=20$ meV and $q_c/k_F=5\times10^{-4}$). At zero repulsion, $T_{\rm pair}=0.04935$ meV ($0.573$ K), $\Delta_{\rm sc}(0)\simeq0.0981$ meV, and the condensation energy at $T=0.010$ meV is approximately $-0.0306$ meV per patch. With $U_s=0.045$ meV and $U_t=0.009648$ meV, the singlet and helical gaps are $0.07503$ and $0.09316$ meV, and the condensation energies are $-0.01991$ and $-0.02829$ meV, respectively, in agreement with the selection theorem.

\subsection{Radial corrections: a parametrically weak singlet preference}

Cooper pairing samples a finite energy interval around the Fermi surface. Scattering between states with unequal momentum magnitudes can therefore lift the equal-radius degeneracy.
For incoming and outgoing momenta with unequal radii, the overlap identities $|\langle u_{\bm k h}|u_{\bm k'h}\rangle|^2=\cos^2(\varphi/2)$ and $|\langle u_{\bm k h}|u_{\bm k',-h}\rangle|^2=\sin^2(\varphi/2)$ give
\begin{align}
A_{\bm k\bm k'}&=\frac{(k+k')^2}{4}\cos^2(\varphi/2),\nonumber\\
B_{\bm k\bm k'}&=\frac{(k-k')^2}{4}\sin^2(\varphi/2).
\end{align}
In the time-reversed intrahelicity-pair subspace, the attraction is the matrix $U\left(\begin{smallmatrix}A&B\\B&A\end{smallmatrix}\right)$. Its symmetric and antisymmetric combinations give
\begin{align}
K_s&=U(A_{\bm k\bm k'}+B_{\bm k\bm k'}),\nonumber\\K_t&=U(A_{\bm k\bm k'}-B_{\bm k\bm k'}),\nonumber\\
& {K_s-K_t=\frac{U}{2}(k-k')^2\sin^2(\varphi/2).}\label{eq:radialsplit}
\end{align}
For near-forward transfers with $|k-k'|=O(q_c)$, $|\varphi|=O(q_c/k_F)$ and both radii near $k_F$, the relative kernel difference is $O[(q_c/k_F)^4]$. The Gaussian suppresses large transfers. At $q_c/k_F=5\times10^{-4}$ the fourth power is $6.25\times10^{-14}$. This motivates retaining the leading equal-radius spin projection in the radial patch of Sec.~\ref{sec:pair}. The scaling concerns local intrahelicity-pair kernel elements; a full off-shell eigenvalue calculation would also include interhelicity anomalous components. Static Rashba splitting, lattice anisotropy and other vertices can alter the degeneracy.

\subsection{Retarded self-energy equations}\label{sec:retarded}
For the electric Rashba interaction alone, when the field response time is comparable to electronic time scales, exchange modifies electronic propagation as well as pairing. An Eliashberg-type description~\cite{Eliashberg1960} treats the frequency-dependent normal and pairing self-energies self-consistently.
Let $\omega_n=(2n+1)\pi T$ ($n\in\mathbb Z$) denote fermionic Matsubara energies, the discrete imaginary-frequency variables appropriate to electrons at finite temperature~\cite{Matsubara1955}. The anomalous self-energy $\Phi_n$ describes pairing (mixing electrons and holes), while the dimensionless normal renormalization $Z_n$ describes the interaction-induced change in the frequency dependence of electronic propagation. In a Nambu representation, which groups electron and hole amplitudes, the projected Green function for a real pure-channel $\Phi_n$ has inverse $\mathcal G^{-1}=\ii\omega_n Z_n\tau_0-\xi\tau_z-\Phi_n\tau_x$, where $\tau_i$ are particle-hole Pauli matrices and $\tau_0$ the identity. The frequency-dependent gap is $\Delta_n=\Phi_n/Z_n$. We retain a particle-hole-symmetric Gaussian patch and neglect the normal self-energy component that shifts the bare electronic dispersion.

Both self-energies arise from Rashba exchange. The normal diagram has spin factor $\R_{\bm K}G\R_{\bm K}=K^2G$ for spin-symmetric propagator $G$, and the pairing diagram uses Eq.~\eqref{eq:spinidentities}. Applying the same radial approximation gives
\begin{align}
D_{nm}&=\frac{\Om^2}{\Om^2+(\omega_n-\omega_m)^2},\nonumber\\
\mathcal I_n&=\int\dd\xi\,\frac{p(\xi)}{(\omega_n Z_n)^2+\xi^2+|\Phi_n|^2},\nonumber\\
\Phi_n&=\W T\sum_m D_{nm}\Phi_m\mathcal I_m,\label{eq:eliphi}\\
Z_n&=1+\frac{\W T}{\omega_n}\sum_m D_{nm}\omega_mZ_m\mathcal I_m.\label{eq:eliz}
\end{align}
Here $D_{nm}$ is dimensionless, $\mathcal I_n$ has units of inverse energy squared, and $\Phi_n$ has units of energy. We hold the boson propagator fixed and use the bare electron--boson vertex (Appendix~\ref{sec:vertex}). Setting $D_{nm}=1$ and $Z_n=1$ in the symmetric frequency sum recovers the instantaneous model. At finite $\Om$, setting only $Z_n=1$ isolates the pairing contribution.

In the normal state ($\Phi=0$), solve Eq.~\eqref{eq:eliz} for $Z_n^{(N)}$ and define $\mathcal I_n^{(N)}$ accordingly. The linearized instability is the temperature where the largest eigenvalue of the symmetric matrix
\begin{equation}
\mathsf L_{nm}=\W T\sqrt{\mathcal I_n^{(N)}}D_{nm}\sqrt{\mathcal I_m^{(N)}}
\end{equation}
reaches unity. At fixed $\W$ and $p(\xi)$, the instantaneous linearized matrix is
\begin{equation}
\mathsf L_{nm}^{\rm inst}=\W T\sqrt{\mathcal I_n^{(0)}}\sqrt{\mathcal I_m^{(0)}},\qquad
\mathcal I_n^{(0)}=\int\dd\xi\,\frac{p(\xi)}{\omega_n^2+\xi^2}.
\end{equation}
Since $0<D_{nm}\leq1$ and $\mathcal I_n^{(N)}\leq\mathcal I_n^{(0)}$ for $Z_n^{(N)}\geq1$, the retarded matrix is bounded elementwise by the nonnegative instantaneous matrix. Monotonicity of the spectral radius for nonnegative matrices therefore gives
\begin{equation}
\Lambda_{\max}^{\rm ret}(T)\leq\Lambda_{\max}^{\rm inst}(T).
\end{equation}
As the instantaneous pairing eigenvalue decreases with increasing temperature, this implies $T_{\rm pair}^{\rm ret}\leq T_{\rm pair}^{\rm inst}$ in this projected purely attractive model. This comparison holds at fixed static attraction and radial distribution, without Coulomb repulsion; it is not a general statement about retardation in superconductors.

For $X_n=\sqrt{(\omega_nZ_n)^2+|\Phi_n|^2}$ the integral can be evaluated as
\begin{equation}
\mathcal I(X_n)=\frac{\sqrt{\pi/2}}{E_q X_n}\operatorname{erfcx}\left(\frac{X_n}{\sqrt2 E_q}\right),\label{eq:gaussI}
\end{equation}
where $\operatorname{erfcx}(x)=e^{x^2}\operatorname{erfc}(x)$ is the scaled complementary error function. Table~\ref{tab:retarded} reports the numerical instability-temperature scan. For $\Om=0.20$ meV and $T=0.010$ meV, the nonlinear zero-repulsion solution has $\Phi_0=0.05556$ meV, $Z_0=1.28016$ and $\Delta_0\simeq0.0434$ meV, substantially below the dispersive gap.

\begin{table}[t]
\caption{\label{tab:retarded}Pair-formation temperatures of the projected retarded equations with $\W=0.20$ meV, $E_q=0.020$ meV, and no Coulomb term. The asymptotic instantaneous result is $0.573$ K.}
\begin{ruledtabular}
\begin{tabular}{ccc}
$\Om$ (meV)&$T_{\rm pair}$ (K), full $Z_n$&$T_{\rm pair}$ (K), $Z_n=1$\\\hline
0.10&0.152&0.290\\0.20&0.228&0.354\\0.50&0.346&0.446\\1.00&0.427&0.499\\5.00&0.535&0.556\\20.0&0.563&0.568
\end{tabular}
\end{ruledtabular}
\end{table}

\subsection{Complex-channel stationary functional and stability}\label{sec:retfree}
For the electric Rashba interaction with channel-dependent Coulomb repulsion (and no magnetic exchange), retarded exchange renormalizes electronic propagation. Consequently, the singlet and triplet free energies must include both normal and anomalous self-energies, including the normal reference state~\cite{BardeenStephen1964}.
Set $\eta_n=\omega_n(Z_n-1)$ and allow complex anomalous components $\Phi_{s,n}$ and $\Phi_{t,n}$. A phenomenological Coulomb cutoff $E_c>0$ defines the frequency envelope $u_n=E_c/\sqrt{E_c^2+\omega_n^2}$ and the real symmetric interaction matrices
\begin{align}
\mathsf K_{\ell,nm}&=\W D_{nm}-U_\ell u_nu_m,\quad \ell=s,t,\nonumber\\
\Phi_{h,n}&=\Phi_{s,n}+h\Phi_{t,n},\nonumber\\
A_{nh}(\xi)&=(\omega_n+\eta_n)^2+\xi^2+|\Phi_{h,n}|^2,\quad h=\pm1.
\end{align}
The vector $\eta$ is real and common to both helicities, which is consistent for pure channels and for the imaginary opposite-channel perturbations considered below. A general mixed state with unequal helicity gap magnitudes may require separate normal self-energies. The finite-frequency-grid stationary functional is
\begin{align}
\mathcal F[\Phi_s,\Phi_t,\eta]=&\sum_{\ell=s,t}\Phi_\ell^\dagger\mathsf K_\ell^{-1}\Phi_\ell+\eta^T(\W\mathsf D)^{-1}\eta\nonumber\\
&-\frac T2\sum_{n,h}\int\dd\xi\,p(\xi)\ln\frac{A_{nh}(\xi)}{\omega_n^2+\xi^2},\label{eq:retF}
\end{align}
Here $\mathsf D$ denotes the matrix $D_{nm}$; inverses are restricted to nonsingular retained subspaces (or interpreted by continuity in the equations). Repulsive eigenvalues make this a stationary auxiliary-field functional rather than a globally convex free energy. It is frequency projected with fixed boson propagator, in contrast to a full microscopic Luttinger--Ward functional of the interacting propagators~\cite{LuttingerWard1960}. With $\mathcal I_{nh}=\int\dd\xi\,p(\xi)/A_{nh}(\xi)$, variation gives
\begin{align}
\Phi_{s,n}&=\frac T2\sum_m\mathsf K_{s,nm}\sum_h\Phi_{h,m}\mathcal I_{mh},\nonumber\\
\Phi_{t,n}&=\frac T2\sum_m\mathsf K_{t,nm}\sum_h h\Phi_{h,m}\mathcal I_{mh},\nonumber\\
\eta_n&=\frac{\W T}{2}\sum_m D_{nm}(\omega_m+\eta_m)\sum_h\mathcal I_{mh}.\label{eq:twochannel}
\end{align}
At a stationary point one can eliminate the inverse matrices using these equations:
\begin{align}
\mathcal F_{\rm on}=&\frac T2\sum_{n,h}[|\Phi_{h,n}|^2+\eta_n(\omega_n+\eta_n)]\mathcal I_{nh}\nonumber\\
&-\frac T2\sum_{n,h}\int\dd\xi\,p(\xi)\ln\frac{A_{nh}(\xi)}{\omega_n^2+\xi^2}.\label{eq:onshell}
\end{align}
The normal reference $\mathcal F_N$ uses its own self-consistent $\eta_N$ at the same $T$, $\W$ and $\Om$. At $\W=0.20$ meV, $E_q=0.020$ meV, $\Om=0.20$ meV, $T=0.010$ meV, $E_c=2.0$ meV and $U_t/U_s=0.2144$, Table~\ref{tab:energy} gives the condensation energies $\delta\mathcal F_\ell=\mathcal F_{{\rm on},\ell}-\mathcal F_N$ in meV per normalized patch. The right panel of Fig.~\ref{fig:pairing} shows that the singlet loses condensation energy more rapidly as the repulsion increases.
\begin{table}[h]
\caption{\label{tab:energy}Pure-channel stationary free energies and leading opposite-channel imaginary-perturbation eigenvalues at $U_s=0.045$ meV. The no-repulsion condensation energy is $-0.006260$ meV per patch for either pure channel.}
\begin{ruledtabular}\begin{tabular}{lcc}
Branch&$\delta\mathcal F$ (meV)&$\Lambda_{\rm opp}$\\\hline
Normal&0&---\\Singlet&$-0.002228$&1.27432\\Helical&$-0.005298$&0.77933
\end{tabular}\end{ruledtabular}
\end{table}

To test stability against the competing channel, perturb a real singlet saddle by $\Phi_{t,n}=\ii\varepsilon_n$, with real infinitesimal $\varepsilon_n$. This relative phase of $\pi/2$ gives equal squared helicity gaps $\Phi_{s,n}^2+\varepsilon_n^2$, leaving the denominators and $\eta_n$ unchanged to linear order. The opposite-channel equation is $\varepsilon_n=T\sum_m\mathsf K_{t,nm}\mathcal I_m^{(s)}\varepsilon_m$, where $\mathcal I_m^{(s)}$ is the integral on the singlet branch. An eigenvalue greater than unity indicates an instability. The symmetric matrix is
\begin{equation}
\mathsf L_{t|s}=T\sqrt{\mathsf I_s}\,\mathsf K_t\sqrt{\mathsf I_s},\quad (\mathsf I_s)_{nm}=\delta_{nm}\mathcal I_n^{(s)}.
\end{equation}
By interchanging $s,t$ one obtains $\mathsf L_{s|t}$ about the helical saddle. Since $\mathsf K_t-\mathsf K_s=(U_s-U_t)\bm u\bm u^T$ is positive semidefinite for $U_s>U_t$, the singlet's transformed gap vector $\bm v=\sqrt{\mathsf I_s}\bm\Phi_s$ has a triplet Rayleigh quotient
\begin{equation}
\frac{\bm v^T\mathsf L_{t|s}\bm v}{\bm v^T\bm v}=1+T(U_s-U_t)\frac{|\bm u^T\sqrt{\mathsf I_s}\bm v|^2}{\bm v^T\bm v}>1
\end{equation}
provided the overlap is nonzero. Table~\ref{tab:energy} confirms an instability of the singlet toward an imaginary triplet component and stability of the helical branch against the reverse perturbation. This test is restricted to the imaginary opposite-channel direction; general real or mixed perturbations can require helicity-dependent normal self-energies.

\subsection{Control of the retarded approximation}\label{sec:vertex}
Vertex corrections modify the electron--field scattering amplitude beyond one-boson exchange. Migdal's argument suppresses these corrections when the bosonic energy is small on the relevant electronic scale~\cite{Migdal1958,Eliashberg1960}. For sharply forward-focused scattering the typical electronic transfer is $E_q$, so a small $\Om/\mu$ alone is insufficient~\cite{Rademaker2016}.
At the chosen retarded point, $\Om/\mu=0.01$, $\Om/E_q=10$, $\W/\Om=1$ and $\lambda_{\rm patch}\simeq3.99$. Consider the leading vertex triangle (two internal electron propagators connected by one exchanged boson) at zero external momentum and bosonic-frequency transfer, with external fermionic energy $\omega_0=\pi T$. Using Fermi-surface Rashba factors and the dressed normal propagator $G_m(\xi)=[\ii(\omega_m+\eta_m^{(N)})-\xi]^{-1}$, the dimensionless integral, up to a diagram sign convention, is
\begin{align}
\mathcal V_{\rm diag}&=\W T\sum_m D_{0m}\int\dd\xi\,p(\xi)G_m(\xi)^2,\nonumber\\
\int\dd\xi\,p(\xi)G_m(\xi)^2&=-\frac{1-X_m^2\mathcal I(X_m)}{E_q^2},\nonumber\\ X_m&=|\omega_m+\eta_m^{(N)}|.\label{eq:vertexdiag}
\end{align}
The last identity follows by integration by parts with $p'(\xi)=-\xi p(\xi)/E_q^2$. The bound $|\mathcal V_{\rm diag}|\leq\W T\sum_m D_{0m}/X_m^2$ is at most $\W/(4T)$ for $Z_m^{(N)}\geq1$. On the symmetric 200-frequency grid, $\mathcal V_{\rm diag}\simeq-1.69$ and the first bound is $2.43$. This zero-transfer estimate is of order unity, indicating that the retarded pairing scales and energies are not quantitatively controlled at these parameters. A full vertex calculation must include its momentum and frequency dependence, boson polarization and the electromagnetic terms. The exact uniform solution and bare selection rule require no such approximation.

\subsection{Numerical implementation}
For the retarded equations, use $n=-N_\omega,\ldots,N_\omega-1$, with $N_\omega$ the number of positive frequencies. The radial integral is evaluated with Eq.~\eqref{eq:gaussI}. The complex functional is differentiated with respect to the conjugate anomalous components and the real normal component. In particular $\partial\mathcal F/\partial\Phi_s^*=\mathsf K_s^{-1}\Phi_s-(T/2)\sum_h\Phi_h\mathcal I_h$, with elementwise products implied. The corresponding triplet variation includes $h$; the real normal derivative is $2(\W\mathsf D)^{-1}\eta-T\sum_h(\omega+\eta)\mathcal I_h$. These yield Eq.~\eqref{eq:twochannel}. Multiplication by the self-energies gives Eq.~\eqref{eq:onshell} without explicit inversion. The nonlinear equations are solved by simultaneous fixed-point iteration with mixing fraction 0.35, at most 30000 iterations, absolute residual tolerance $2\times10^{-12}$ meV, and 100-node Gauss--Hermite quadrature for the logarithmic determinant. At $T=0.010$ meV and $N_\omega=100$ the largest retained Matsubara magnitude is $6.25$ meV. The pure branches start from a constant anomalous self-energy $0.07$ meV and zero normal correction, with the normal reference solved separately. A cutoff scan for the helical branch at $U_s=0.045$ meV is
\begin{center}\begin{tabular}{ccc}\toprule
$N_\omega$&$\delta\mathcal F_t$ (meV)&$\Phi_{t,0}$ (meV)\\\midrule
70&$-0.00529819$&0.05194601\\100&$-0.00529800$&0.05194560\\140&$-0.00529793$&0.05194546\\\bottomrule\end{tabular}\end{center}
An independent calculation with 100 positive frequencies gives $-0.00529796$ meV and $0.05194546$ meV.

At $U_s=0.090$ meV the singlet condensation energy is $-3.85\times10^{-5}$ meV while the helical value remains $-0.004383$ meV. An iteration initialized with real singlet and triplet components converged to the singlet saddle. Stability against complex perturbations is assessed in Appendix~\ref{sec:retfree}. The instability temperatures use a symmetric Matsubara cutoff with maximum magnitude at least $\max(6~\mathrm{meV},12\Om)$ and a normal-state residual tolerance of $10^{-11}$ meV, followed by a largest-eigenvalue bracketing search. The vertex triangle uses the same normal solution and radial integral; no claim of convergence of the full vertex expansion is made.

The topology of a retarded paired state is unchanged if it remains adiabatically connected to the static helical state while preserving time-reversal symmetry and without a closing of the bulk gap or a singularity of the Green function.

\section{Multimode TM cavities and the quasistatic limit}
\label{app:multimode_TM}

The enhancement of electron-photon interactions through
electromagnetic confinement depends on the microscopic
electronic operator coupled to the cavity field.
In Ref.~\cite{Schlawin2019}, cavity-mediated superconductivity
originates from an effective interaction between electronic
currents generated by virtual photon exchange.
However, as demonstrated in Ref.~\cite{Andolina2024},
the electromagnetic response of deep-subwavelength
nanoplasmonic cavities is predominantly electrostatic,
rather than magnetostatic. Consequently, electric-field
confinement does not provide the enhancement of the
transverse current-current interaction required for
Amperean superconductivity.

The situation considered in the present work is different.
The electronic coupling originates from the electric-field
dependence of the Rashba spin-orbit interaction.
Therefore, the predominantly electrostatic character of
the electromagnetic response under strong confinement,
which constitutes an obstacle to Amperean superconductivity,
is favorable for the interaction considered here.

In this Appendix, we establish this distinction by deriving
the effective electron-electron interaction in a planar
multimode cavity. We first consider the fundamental
transverse branch, retaining the entire continuum of
in-plane photon momenta, and subsequently include the
complete TM spectrum. We then formulate the interaction
in terms of the electromagnetic Green's function,
following the approach of Ref.~\cite{Andolina2024}.

\subsection{Electromagnetic modes of a planar TM cavity}

Consider two infinite parallel conducting mirrors located
at $z=\pm d/2$, separated by a homogeneous dielectric of
permittivity $\epsilon=\epsilon_0\epsilon_r$, as sketched in Fig.~4.
The two-dimensional electron gas is located at $z=0$.
We introduce a lateral quantization area $S$, which is
taken to infinity at the end of the calculation.

In the Coulomb gauge, the source-free electromagnetic
modes satisfy
\begin{equation}
\nabla\cdot\bm A=0,
\qquad
\left(
\nabla^2+\frac{\omega^2}{c_m^2}
\right)\bm A=0,
\label{eq:app_TM_Maxwell}
\end{equation}
where
\begin{equation}
c_m=\frac{1}{\sqrt{\mu_0\epsilon}}.
\end{equation}

The perfect-conductor boundary conditions are
\begin{equation}
\bm E_\parallel(z=\pm d/2)=0,
\qquad
B_z(z=\pm d/2)=0.
\end{equation}

Owing to translational invariance in the electronic plane,
the normal modes are labeled by the in-plane momentum
$\bm q$ and the transverse mode index $n$.
Introducing
\begin{equation}
k_n=\frac{n\pi}{d},
\qquad
K_{\bm qn}=\sqrt{q^2+k_n^2},
\end{equation}
we obtain the TM dispersion
\begin{equation}
 {
\omega_{\bm qn}
=
c_m\sqrt{q^2+\frac{n^2\pi^2}{d^2}},
\qquad n=0,1,2,\ldots.
}
\label{eq:app_TM_dispersion}
\end{equation}

The normalized TM mode functions are
\begin{align}
\bm u_{\bm qn}(z)
={}&
C_n\frac{q}{K_{\bm qn}}
\cos[k_n(z+d/2)]\hat{\bm z}
\nonumber\\
&-
iC_n\frac{k_n}{K_{\bm qn}}
\sin[k_n(z+d/2)]\hat{\bm q},
\label{eq:app_TM_mode}
\end{align}
where
\begin{equation}
C_n=\sqrt{\frac{2-\delta_{n0}}{d}}.
\end{equation}
The full spatial dependence of each mode is
$S^{-1/2}e^{i\bm q\cdot\bm r}\bm u_{\bm qn}(z)$.

The mode functions satisfy the Coulomb-gauge condition
\begin{equation}
i\bm q\cdot\bm u_{\bm qn,\parallel}
+\partial_z u_{\bm qn,z}=0
\end{equation}
and the normalization condition
\begin{equation}
\int_{-d/2}^{d/2}dz\,
|\bm u_{\bm qn}(z)|^2=1.
\end{equation}

The quantized vector potential is therefore
\begin{align}
\hat{\bm A}(\bm r,z)
={}&
\sum_{\bm q,n}
\sqrt{\frac{\hbar}{2\epsilon S\omega_{\bm qn}}}
\nonumber\\
&\times
\left[
\bm u_{\bm qn}(z)e^{i\bm q\cdot\bm r}
a_{\bm qn}
+\mathrm{H.c.}
\right],
\label{eq:app_TM_quantization}
\end{align}
and the photon Hamiltonian is
\begin{equation}
H_{\mathrm{ph}}
=
\sum_{\bm q,n}
\hbar\omega_{\bm qn}
\left(a_{\bm qn}^{\dagger}a_{\bm qn}
+\frac12\right).
\end{equation}

The electric and magnetic fields follow from
\begin{equation}
\hat{\bm E}_T=-\partial_t\hat{\bm A},
\qquad
\hat{\bm B}=\nabla\times\hat{\bm A}.
\end{equation}

At the electronic plane, the perpendicular electric field
has the expansion
\begin{align}
\hat E_z(\bm r)
={}&
i\sum_{\bm q,n}
\mathcal E_{\bm qn}
\left[
a_{\bm qn}e^{i\bm q\cdot\bm r}
-a_{\bm qn}^{\dagger}e^{-i\bm q\cdot\bm r}
\right],
\end{align}
where
\begin{equation}
 {
\mathcal E_{\bm qn}
=
\sqrt{\frac{\hbar\omega_{\bm qn}}{2\epsilon S}}
C_n\frac{q}{K_{\bm qn}}
\cos\left(\frac{n\pi}{2}\right).
}
\label{eq:app_TM_Ezpf}
\end{equation}

The corresponding in-plane magnetic field can be written as
\begin{align}
\hat{\bm B}_\parallel(\bm r)
={}&
i\sum_{\bm q,n}
\mathcal B_{\bm qn}\hat{\bm t}_{\bm q}
\nonumber\\
&\times
\left[
a_{\bm qn}e^{i\bm q\cdot\bm r}
-a_{\bm qn}^{\dagger}e^{-i\bm q\cdot\bm r}
\right],
\end{align}
where
\begin{equation}
\hat{\bm t}_{\bm q}
=
\hat{\bm q}\times\hat{\bm z}
\end{equation}
and
\begin{equation}
 {
\mathcal B_{\bm qn}
=
\sqrt{\frac{\hbar}{2\epsilon S\omega_{\bm qn}}}
C_nK_{\bm qn}
\cos\left(\frac{n\pi}{2}\right).
}
\label{eq:app_TM_Bzpf}
\end{equation}

Only even transverse indices contribute to $E_z$ and
$\bm B_\parallel$ at the symmetry plane.
Conversely, the in-plane electric field of the TM modes
vanishes at this plane for even $n$.

In the following, we retain the full continuum of in-plane
momenta, with the thermodynamic-limit convention
\begin{equation}
\frac{1}{S}\sum_{\bm q}
\longrightarrow
\int\frac{d^2q}{(2\pi)^2}.
\end{equation}

\subsection{Fundamental transverse branch}

The fundamental branch, $n=0$, is particularly relevant
to a strongly compressed planar cavity. Its mode function
and dispersion are
\begin{equation}
\bm u_{\bm q0}(z)=\frac{\hat{\bm z}}{\sqrt d},
\qquad
 {
\omega_{\bm q0}=c_mq.
}
\label{eq:app_TM_fundamental}
\end{equation}

This branch is the transverse-electromagnetic mode of the
parallel-plate geometry and may be regarded as the $n=0$
member of the TM family. The structure of the modes is quasi-electrostatic along the z-axis but propagating in plane. 

The vector potential is entirely perpendicular to the
electronic plane,
\begin{align}
\hat{\bm A}(\bm r)
={}&
\hat{\bm z}
\sum_{\bm q}
\sqrt{\frac{\hbar}{2\epsilon Sd\omega_{\bm q0}}}
\nonumber\\
&\times
\left(
a_{\bm q0}e^{i\bm q\cdot\bm r}
+\mathrm{H.c.}
\right).
\end{align}

The corresponding zero-point field amplitudes are
\begin{equation}
 {
\mathcal E_{\bm q0}
=
\sqrt{\frac{\hbar\omega_{\bm q0}}{2\epsilon Sd}},
\qquad
\mathcal B_{\bm q0}
=
\frac{\mathcal E_{\bm q0}}{c_m}.
}
\label{eq:app_TM_fundamental_fields}
\end{equation}

An important feature of Eq.~(\ref{eq:app_TM_fundamental})
is that the photon frequency is independent of the mirror
separation. At fixed nonzero in-plane momentum, reducing
$d$ therefore increases the vacuum field amplitudes
according to
\begin{equation}
\mathcal E_{\bm q0},\mathcal B_{\bm q0}
\propto d^{-1/2}.
\end{equation}
Nevertheless, as
shown below, enhancement of an individual mode does not
necessarily imply enhancement of the complete 
electromagnetic interaction.


The quasistatic limit relevant to the effective electronic
interaction will be established from the
frequency-dependent electromagnetic Green's function.

\subsection{Electron-photon coupling and photon elimination}

The electronic Hamiltonian is
\begin{equation}
H_e=
\sum_{\bm k}
\xi_{\bm k}c_{\bm k}^{\dagger}c_{\bm k},
\end{equation}
where $c_{\bm k}$ is a two-component spinor.

The coupling to the perpendicular electric field follows
from the field dependence of the Rashba coefficient,
\begin{equation}
\alpha_R(E_z)
=
\alpha_R(0)+\beta_RE_z+\cdots,
\;
\beta_R=
\left.\frac{\partial\alpha_R}{\partial E_z}\right|_{E_z=0}.
\end{equation}

For a spatially nonuniform electromagnetic field, the
Hermitian Rashba interaction is
\begin{equation}
H_R=
\frac{\beta_R}{2}
\int d^2r\,
\psi^\dagger(\bm r)
\left\{
\hat E_z(\bm r),\hat R
\right\}
\psi(\bm r),
\end{equation}
where
\begin{equation}
\hat R=-i\partial_y s_x+i\partial_xs_y.
\end{equation}

Equivalently, introducing the Hermitian Rashba density
\begin{equation}
\mathcal R(\bm r)
=
\frac12
\left[
\psi^\dagger\hat R\psi
+
(\hat R\psi)^\dagger\psi
\right],
\end{equation}
we may write
\begin{equation}
H_R=
\beta_R\int d^2r\,
\hat E_z(\bm r)\mathcal R(\bm r).
\end{equation}

The corresponding momentum-space vertex is
\begin{equation}
 {
R_{\bm k,\bm k'}
=
\frac{k_y+k_y'}{2}s_x
-
\frac{k_x+k_x'}{2}s_y.
}
\label{eq:app_TM_Rashba_vertex}
\end{equation}

The interaction with the in-plane magnetic field is
\begin{equation}
H_Z=
-\mu_s\int d^2r\,
\hat{\bm B}_\parallel(\bm r)
\cdot\bm S(\bm r),
\end{equation}
where
\begin{equation}
\bm S(\bm r)=
\psi^\dagger(\bm r)\bm s\psi(\bm r),
\qquad
\mu_s=\frac{g^*\mu_B}{2}.
\end{equation}

Defining the Fourier components
\begin{align}
\mathcal R_{\bm q}
&=
\sum_{\bm k}
c_{\bm k+\bm q}^{\dagger}
R_{\bm k+\bm q,\bm k}
c_{\bm k},
\\
\bm S_{\bm q}
&=
\sum_{\bm k}
c_{\bm k+\bm q}^{\dagger}
\bm s\,c_{\bm k},
\end{align}
the linear electron-photon interaction becomes
\begin{align}
H_{\mathrm{int}}
={}&
i\sum_{\bm q,n}
a_{\bm qn}
\left[
\beta_R\mathcal E_{\bm qn}\mathcal R_{\bm q}
\right.
\nonumber\\
&\left.
-\mu_s\mathcal B_{\bm qn}
\hat{\bm t}_{\bm q}\cdot\bm S_{\bm q}
\right]
+\mathrm{H.c.}
\end{align}

Following the photon-elimination procedure employed in
Ref.~\cite{Schlawin2019}, we introduce an anti-Hermitian
Schrieffer--Wolff generator $\mathcal S$ satisfying
\begin{equation}
[\mathcal S,H_e+H_{\mathrm{ph}}]
=-H_{\mathrm{int}}.
\end{equation}
To second order in the electron-photon coupling, the
effective electronic Hamiltonian is
\begin{equation}
H_{\mathrm{eff}}
=
H_e+
\frac12P_0[\mathcal S,H_{\mathrm{int}}]P_0
+H_{\mathrm{comp}}
+\cdots,
\end{equation}
where $P_0$ projects onto the photon vacuum and
$H_{\mathrm{comp}}$ denotes the electromagnetic completion
terms discussed below.

For an electronic transition of energy $\Delta\xi$,
the virtual-photon denominators contain the combination
\begin{equation}
\frac{1}{\Delta\xi-\hbar\omega_{\bm qn}}
-
\frac{1}{\Delta\xi+\hbar\omega_{\bm qn}}
=
\frac{2\hbar\omega_{\bm qn}}
{(\Delta\xi)^2-(\hbar\omega_{\bm qn})^2}.
\end{equation}
In the dispersive limit,
$|\Delta\xi|\ll\hbar\omega_{\bm qn}$, this reduces to 
$ \displaystyle -\frac{2}{\hbar\omega_{\bm qn}}$.

The frequency-dependent formulation follows equivalently
by Gaussian integration over the harmonic photon modes.
For a bosonic Matsubara angular frequency $\nu$, the
relevant oscillator propagator is
\begin{equation}
D_{\bm qn}(i\nu)
=
\frac{2\omega_{\bm qn}}
{\hbar(\nu^2+\omega_{\bm qn}^2)}.
\end{equation}

The resulting bare electric exchange kernel is
\begin{equation}
U_R^{\mathrm{bare}}(q,i\nu)
=
S\beta_R^2
\sum_n\mathcal E_{\bm qn}^2
D_{\bm qn}(i\nu),
\label{eq:app_TM_bare_definition}
\end{equation}
while the magnetic exchange kernel is
\begin{equation}
U_B^{\mathrm{bare}}(q,i\nu)
=
S\mu_s^2
\sum_n\mathcal B_{\bm qn}^2
D_{\bm qn}(i\nu).
\end{equation}

In the static limit, their contribution to the normal-ordered
two-particle Hamiltonian is
\begin{align}
H_{\mathrm{ex}}
=
-\frac{1}{2S}\sum_{\bm q}
\big[
&U_R^{\mathrm{bare}}(q,0)
:\mathcal R_{\bm q}\mathcal R_{-\bm q}:
\nonumber\\
+{}&
U_B^{\mathrm{bare}}(q,0)
:
(\hat{\bm t}_{\bm q}\cdot\bm S_{\bm q})
\nonumber\\
&\hspace{18mm}\times
(\hat{\bm t}_{\bm q}\cdot\bm S_{-\bm q})
:
\big].
\label{eq:app_TM_exchange_H}
\end{align}

There is also a mixed electric-magnetic kernel.
For the reciprocal planar geometry, the contributions
from counterpropagating modes cancel in the static limit.
The remaining dynamical mixed response is odd in the
transferred Matsubara frequency and is not considered
in the static pairing analysis below.

\subsection{Exchange interaction from the fundamental branch}

Retaining only the fundamental transverse branch, but all
in-plane photon momenta, Eqs.~(\ref{eq:app_TM_fundamental_fields})
and (\ref{eq:app_TM_bare_definition}) give
\begin{equation}
 {
U_R^{(0)}(q,i\nu)
=
\frac{\beta_R^2}{\epsilon d}
\frac{c_m^2q^2}{\nu^2+c_m^2q^2}.
}
\label{eq:app_TM_R0}
\end{equation}

Similarly,
\begin{equation}
 {
U_B^{(0)}(q,i\nu)
=
\frac{\mu_0\mu_s^2}{d}
\frac{c_m^2q^2}{\nu^2+c_m^2q^2}.
}
\label{eq:app_TM_B0}
\end{equation}

For nonzero $q$, the static limits are
\begin{equation}
U_R^{(0)}(q,0)=\frac{\beta_R^2}{\epsilon d},
\qquad
U_B^{(0)}(q,0)=\frac{\mu_0\mu_s^2}{d}.
\label{eq:app_TM_static0}
\end{equation}

Both bare interactions consequently exhibit an inverse
dependence on the mirror separation.

The fundamental transverse branch should not be confused
with a single electromagnetic mode. Although only one
transverse index is retained, the entire continuum of
in-plane photon momenta contributes to the interaction.

For an electronic scattering process near the Fermi surface,
\begin{equation}
|\Delta\xi|
\lesssim\hbar v_Fq,
\end{equation}
and hence
\begin{equation}
\frac{|\Delta\xi|}{\hbar\omega_{\bm q0}}
\lesssim
\frac{v_F}{c_m}.
\end{equation}

The dispersive approximation is therefore appropriate
for on-shell electronic scattering when $v_F\ll c_m$.
However, this condition does not establish the validity
of the static approximation for all independent frequency
transfers entering a dynamical gap equation.

\subsection{Summation over the complete TM spectrum}

We now include all transverse branches in
Eq.~(\ref{eq:app_TM_dispersion}).
Using Eq.~(\ref{eq:app_TM_Ezpf}), the electric exchange
kernel becomes
\begin{equation}
U_R^{\mathrm{TM}}(q,i\nu)
=
\frac{\beta_R^2}{\epsilon}
\sum_{n=0}^{\infty}
C_n^2
\cos^2\left(\frac{n\pi}{2}\right)
\frac{q^2}{q^2+k_n^2+\nu^2/c_m^2}.
\end{equation}

Introducing
\begin{equation}
\kappa=\sqrt{q^2+\frac{\nu^2}{c_m^2}},
\end{equation}
we obtain
\begin{align}
U_R^{\mathrm{TM}}(q,i\nu)
={}&
\frac{\beta_R^2q^2}{\epsilon d}
\left[
\frac{1}{\kappa^2}
\right.
\nonumber\\
&\left.
+
2\sum_{\ell=1}^{\infty}
\frac{1}{\kappa^2+(2\pi\ell/d)^2}
\right].
\end{align}

The transverse mode sum can be evaluated analytically
using the identity
\begin{equation}
\frac1d
\left[
\frac{1}{\kappa^2}
+
2\sum_{\ell=1}^{\infty}
\frac{1}{\kappa^2+(2\pi\ell/d)^2}
\right]
=
\frac{1}{2\kappa}
\coth\left(\frac{\kappa d}{2}\right).
\end{equation}

The complete bare electric exchange kernel is therefore
\begin{equation}
 {
U_R^{\mathrm{TM}}(q,i\nu)
=
\frac{\beta_R^2q^2}{2\epsilon\kappa}
\coth\left(\frac{\kappa d}{2}\right).
}
\label{eq:app_TM_full_R}
\end{equation}

In particular,
\begin{equation}
U_R^{\mathrm{TM}}(q,0)
=
\frac{\beta_R^2q}{2\epsilon}
\coth\left(\frac{qd}{2}\right).
\end{equation}

The ratio between the complete bare exchange and the
fundamental-branch result is
\begin{equation}
 {
\frac{U_R^{\mathrm{TM}}(q,0)}
{U_R^{(0)}(q,0)}
=
\frac{qd}{2}
\coth\left(\frac{qd}{2}\right).
}
\end{equation}

For $qd\ll1$,
\begin{equation}
U_R^{\mathrm{TM}}(q,0)
=
\frac{\beta_R^2}{\epsilon d}
\left[
1+\frac{q^2d^2}{12}
+O(q^4d^4)
\right].
\end{equation}

Consequently, the fundamental transverse branch captures
the leading bare electric exchange for momenta satisfying
$qd\ll1$. For a circular Fermi surface, a sufficient
condition for this approximation throughout the Cooper
scattering phase space is
\begin{equation}
2k_Fd\ll1.
\end{equation}

In contrast, for $qd\gg1$,
\begin{equation}
U_R^{\mathrm{TM}}(q,0)
\longrightarrow
\frac{\beta_R^2q}{2\epsilon},
\end{equation}
which is the corresponding infinite-medium result.

This observation motivates distinguishing the total
electromagnetic exchange from the change induced
specifically by the presence of the mirrors.

\subsection{Dyadic electromagnetic Green's function}

Following the Green's-function approach of
Ref.~\cite{Andolina2024}, we formulate the interaction
directly in terms of the physical electromagnetic
response of the environment.

We define the dyadic Green's function in SI units by
\begin{equation}
\left[
\nabla\times\nabla\times
+
\frac{\nu^2}{c_m^2}
\right]
\bm G(\bm x,\bm x';i\nu)
=
\bm I\delta^{(3)}(\bm x-\bm x'),
\label{eq:app_TM_dyadic}
\end{equation}
with the electromagnetic boundary conditions imposed at
the conducting mirrors.

For a polarization source $\bm P$, Maxwell's equations
give the electric field at imaginary frequency as
\begin{equation}
E_i(\bm x,i\nu)
=
-\mu_0\nu^2
\int d^3x'\,
G_{ij}(\bm x,\bm x';i\nu)
P_j(\bm x',i\nu).
\end{equation}

The electric interaction kernel between polarization
sources is consequently
\begin{equation}
\mathcal K_{ij}(\bm x,\bm x';i\nu)
=
\mu_0\nu^2G_{ij}(\bm x,\bm x';i\nu).
\label{eq:app_TM_Kdyadic}
\end{equation}

The longitudinal and transverse contributions to the
dyadic Green's function can be separated as
\begin{equation}
G_{ij}(\bm x,\bm x';i\nu)
=
\frac{c_m^2}{\nu^2}
\partial_i\partial_j'
g_D(\bm x,\bm x')
+
G_{ij}^{T}(\bm x,\bm x';i\nu),
\label{eq:app_TM_Gdecomposition}
\end{equation}
where $g_D$ is the scalar electrostatic Green's function,
satisfying
\begin{equation}
-\nabla^2g_D(\bm x,\bm x')
=
\delta^{(3)}(\bm x-\bm x')
\end{equation}
with Dirichlet boundary conditions at the grounded
conducting mirrors.

The transverse part admits the spectral representation
\begin{align}
G_{ij}^{T}(\bm x,\bm x';i\nu)
={}&
\frac1S\sum_{\bm q,n,\lambda}
\frac{
u_{\bm qn\lambda,i}(z)
u_{\bm qn\lambda,j}^{*}(z')
}{
K_{\bm qn\lambda}^2+\nu^2/c_m^2
}
\nonumber\\
&\times e^{i\bm q\cdot(\bm r-\bm r')},
\end{align}
where $\lambda$ denotes the electromagnetic polarization.

Only TM modes contribute to the $zz$ component of the
transverse Green's function. In the in-plane Fourier
representation,
\begin{equation}
G_{zz}^{T}(q;z,z';i\nu)
=
\sum_n
\frac{
u_{\bm qn,z}(z)u_{\bm qn,z}^{*}(z')
}{
K_{\bm qn}^2+\nu^2/c_m^2
}.
\end{equation}

Combining the scalar and transverse contributions gives
\begin{align}
\mathcal K_{zz}(q;z,z';i\nu)
={}&
\frac1\epsilon
\partial_z\partial_{z'}g_D(q;z,z')
\nonumber\\
&+
\mu_0\nu^2G_{zz}^{T}(q;z,z';i\nu).
\label{eq:app_TM_full_electric_response}
\end{align}

This expression includes the longitudinal electrostatic
interaction and the transverse electromagnetic response
without identifying either contribution separately with
the total physical interaction.

Equivalently, using completeness of the longitudinal
and transverse electromagnetic projectors, one obtains
\begin{align}
\mathcal K_{zz}(q;z,z';i\nu)
=
\frac1\epsilon\delta(z-z')
\nonumber\\
-
\frac{q^2}{\epsilon}
\sum_n
\frac{
C_n^2
\cos[k_n(z+d/2)]
\cos[k_n(z'+d/2)]
}{
q^2+k_n^2+\nu^2/c_m^2
}.
\label{eq:app_TM_complete_response}
\end{align}

At the center of the cavity, the second term can be
summed analytically, giving
\begin{equation}
 {
\mathcal K_{zz}^{(d)}(q;0,0;i\nu)
=
\frac1\epsilon
\left[
\delta(z-z')
-
\frac{q^2}{2\kappa}
\coth\left(\frac{\kappa d}{2}\right)
\right].
}
\label{eq:app_TM_Kcavity}
\end{equation}

The local contribution is understood distributionally
and must be regularized by the finite transverse
electronic profile $w(z)$.

The physical compression-induced interaction is defined
relative to the same electronic system in the homogeneous
dielectric without the mirrors. In the limit
$d\rightarrow\infty$,
\begin{equation}
\mathcal K_{zz}^{(\infty)}(q;0,0;i\nu)
=
\frac1\epsilon
\left[
\delta(z-z')
-
\frac{q^2}{2\kappa}
\right].
\end{equation}

Subtracting the reference removes the common local
contribution and yields
\begin{align}
\delta\mathcal K_{zz}(q,i\nu)
&=
\mathcal K_{zz}^{(d)}
-\mathcal K_{zz}^{(\infty)}
\nonumber\\
&=
-\frac{q^2}{2\epsilon\kappa}
\left[
\coth\left(\frac{\kappa d}{2}\right)-1
\right].
\end{align}

The cavity-induced Rashba interaction can therefore be
written as
\begin{equation}
\delta V_R(q,i\nu)
=
-\delta U_R(q,i\nu)R_1R_2,
\end{equation}
where
\begin{equation}
 {
\delta U_R(q,i\nu)
=
\frac{\beta_R^2q^2}
{\epsilon\kappa(e^{\kappa d}-1)}.
}
\label{eq:app_TM_final_dynamic}
\end{equation}

This result is the reference-subtracted physical
electric interaction within the effective polarization
model. Its derivation does not depend on retaining an
arbitrarily chosen subset of the electromagnetic modes.

\subsection{Scalar Green's function and the quasistatic limit}

The significance of the predominantly electrostatic
response identified in Ref.~\cite{Andolina2024} becomes
particularly transparent in the quasistatic limit. At frequencies satisfying
\begin{equation}
\frac{|\nu|}{c_mq}\ll1,
\end{equation}
the electromagnetic response between the polarization
sources approaches its electrostatic limit,
\begin{equation}
\bm E\simeq-\nabla\phi.
\end{equation}

For the Rashba coupling, this implies
\begin{equation}
H_R
=
-\beta_R\int d^2r\,
\left.\partial_z\phi(\bm r,z)\right|_{z=0}
\mathcal R(\bm r).
\label{eq:app_TM_scalar_Rashba}
\end{equation}

Importantly, the transition from a propagating
electromagnetic description to a predominantly
electrostatic description does not eliminate the
Rashba vertex.

Indeed, the electric field appearing in
Eq.~(\ref{eq:app_TM_scalar_Rashba}) continues to couple
to the electronic spin-momentum density.

The bound charge associated with the effective Rashba
polarization is
\begin{equation}
\rho_R(\bm r,z)
=
-\partial_zP_z(\bm r,z)
=
\beta_Rw'(z)\mathcal R(\bm r).
\label{eq:app_TM_bound_charge}
\end{equation}

Consequently, a scalar electrostatic potential couples
not only to the ordinary electronic charge density but
also, within the projected material description, to a
spin-dependent polarization charge.

The electrostatic interaction between these polarization
charges is
\begin{equation}
H_{\mathrm{es}}
=
\frac1{2\epsilon}
\int d^3x\,d^3x'\,
\rho_R(\bm x)
g_D(\bm x,\bm x')
\rho_R(\bm x').
\end{equation}

In the planar geometry, the scalar Green's function
satisfies
\begin{equation}
(-\partial_z^2+q^2)
g_D(q;z,z')
=
\delta(z-z'),
\end{equation}
with
\begin{equation}
g_D(q;\pm d/2,z')=0.
\end{equation}

Its explicit form is
\begin{equation}
 {
g_D(q;z,z')
=
\frac{
\sinh[q(z_<+d/2)]
\sinh[q(d/2-z_>)]
}{
q\sinh(qd)
}.
}
\label{eq:app_TM_scalar_G}
\end{equation}

The infinite-medium reference is
\begin{equation}
g_\infty(q;z,z')
=
\frac{e^{-q|z-z'|}}{2q}.
\end{equation}

Using Eq.~(\ref{eq:app_TM_bound_charge}) and integrating
by parts, the cavity-induced electrostatic interaction
becomes
\begin{align}
\delta H_{\mathrm{es}}
={}&
\frac{\beta_R^2}{2\epsilon S}
\sum_{\bm q}
\mathcal R_{\bm q}\mathcal R_{-\bm q}
\nonumber\\
&\times
\int dz\,dz'\,w(z)w(z')
\partial_z\partial_{z'}
[g_D-g_\infty].
\label{eq:app_TM_delta_electrostatic}
\end{align}

For an electronic layer centered at $z=0$, with
transverse width much smaller than $d$, the relevant
derivatives are
\begin{equation}
\partial_z\partial_{z'}g_D
=
\delta(z-z')
-
\frac q2\coth\left(\frac{qd}{2}\right)
\end{equation}
and
\begin{equation}
\partial_z\partial_{z'}g_\infty
=
\delta(z-z')-\frac q2,
\end{equation}
evaluated at the electronic plane.

The common local term cancels under reference subtraction,
and we obtain
\begin{equation}
\left.
\partial_z\partial_{z'}
[g_D-g_\infty]
\right|_{z=z'=0}
=
-\frac{q}{e^{qd}-1}.
\end{equation}

The resulting physical static interaction is
\begin{equation}
 {
\delta H_{\mathrm{es}}
=
-\frac{1}{2S}
\sum_{\bm q}
\frac{\beta_R^2q}{\epsilon(e^{qd}-1)}
:\mathcal R_{\bm q}\mathcal R_{-\bm q}:.
}
\label{eq:app_TM_electrostatic_H}
\end{equation}

Equivalently,
\begin{equation}
 {
\delta U_R(q,0)
=
\frac{\beta_R^2q}{\epsilon(e^{qd}-1)}.
}
\label{eq:app_TM_final_static}
\end{equation}

This is precisely the static limit of the result obtained
from the complete electromagnetic mode expansion,
Eq.~(\ref{eq:app_TM_final_dynamic}).

Thus, the cavity-induced Rashba interaction survives the
quasistatic limit. In this limit, its physical origin is
the modification of the electrostatic interaction between
spin-dependent polarization sources by the conducting
boundaries.

The interaction becomes particularly strong upon
compression:
\begin{equation}
\delta U_R(q,0)
\simeq
\begin{cases}
\displaystyle
\frac{\beta_R^2}{\epsilon d}
\left[
1-\frac{qd}{2}+O(q^2d^2)
\right],
& qd\ll1,
\\[10pt]
\displaystyle
\frac{\beta_R^2q}{\epsilon}e^{-qd},
& qd\gg1.
\end{cases}
\label{eq:app_TM_static_limits}
\end{equation}

Equation~(\ref{eq:app_TM_static_limits}) establishes two
effects of electromagnetic compression. First, the
long-wavelength interaction increases as $d^{-1}$.
Second, the characteristic momentum range over which
the cavity modifies the interaction increases according to
\begin{equation}
q_c\sim d^{-1}.
\end{equation}

The enhancement is therefore not restricted to the
increase in the amplitude of a single electromagnetic
mode. Compression also increases the electronic
scattering phase space affected by the electromagnetic
environment.

\subsection{Real-space interaction and Coulomb suppression}
\label{app:realspace_TM}

The static cavity-induced interaction in
Eq.~\eqref{eq:app_TM_final_static} permits an explicit
characterization of its spatial structure.
For two electrons confined to the symmetry plane,
the real-space Rashba interaction coefficient is
\begin{align}
U_R(r)
&=
\int\frac{\dd^2q}{(2\pi)^2}
e^{\ii\bm q\cdot\bm r}\delta U_R(q,0)
\nonumber\\
&=
\frac{\beta_R^2}{2\pi\epsilon}
\int_0^\infty\dd q\,
\frac{q^2J_0(qr)}{e^{qd}-1},
\end{align}
where $r=|\bm r_1-\bm r_2|$.
Expanding $(e^{qd}-1)^{-1}=\sum_{n=1}^{\infty}e^{-nqd}$
and performing the momentum integration gives
\begin{equation}
 U_R(r)
=
\frac{\beta_R^2}{2\pi\epsilon}
\sum_{n=1}^{\infty}
\frac{2n^2d^2-r^2}
{(n^2d^2+r^2)^{5/2}}.
\label{eq:app_R_realspace_exact}
\end{equation}

The corresponding Hermitian two-electron interaction is
\begin{equation}
\delta\hat V_R(\bm r_1,\bm r_2)
=
-\frac14
\left\{
\hat{\mathcal R}_1,
\left\{
\hat{\mathcal R}_2,  U_R(r)
\right\}
\right\},
\label{eq:app_R_two_particle}
\end{equation}
where
$\hat{\mathcal R}_i=-\ii s_{ix}\partial_{y_i}
+\ii s_{iy}\partial_{x_i}$.
The anticommutators ensure consistency with the
symmetrized momentum-space Rashba vertex.

At short and long distances, respectively,
\begin{equation}
  U_R(r)\simeq
\begin{cases}
\displaystyle
\frac{\beta_R^2}{\pi\epsilon d^3}
\left[
\zeta(3)-3\zeta(5)\frac{r^2}{d^2}
\right],
&r\ll d,\\[10pt]
\displaystyle
\frac{\beta_R^2}{4\pi\epsilon r^3},
&r\gg d,
\end{cases}
\label{eq:app_R_spatial_limits}
\end{equation}
where $\zeta$ is the Riemann zeta function. The exact scalar coefficient $  U_R(r)$ is
positive and monotonically decreasing for all $r$.
The apparent sign change of the short-distance
expansion at $r\sim d$ is an artifact of truncating
the Taylor series outside its regime of validity.
The sign of the effective two-electron interaction
is determined by the spin-momentum structure of
the Rashba vertices.
The peak interaction therefore increases as $d^{-3}$,
whereas its spatial integral satisfies
\begin{equation}
\int\dd^2r\,  U_R(r)
=
\frac{\beta_R^2}{\epsilon d}.
\end{equation}
Unlike the uniform-mode interaction of
Sec.~\ref{sec:uniform}, the multimode interaction
is not all-to-all. Compression increases its
strength while reducing its characteristic spatial
crossover length.

The algebraic tail in
Eq.~\eqref{eq:app_R_spatial_limits} originates from
reference subtraction. Indeed, the transverse
eigenfunction expansion of the scalar Green's
function gives the full confined polarization kernel
at nonzero lateral separation,
\begin{equation}
  K_R^{(d)}(r)
=
\frac{\beta_R^2}{\pi\epsilon d}
\sum_{m=1}^{\infty}
\left(\frac{2\pi m}{d}\right)^2
K_0\left(\frac{2\pi mr}{d}\right),
\end{equation}
where $K_0$ is the modified Bessel function of the
second kind. The cavity-induced coefficient is
\begin{equation}
  U_R(r)
=
\frac{\beta_R^2}{4\pi\epsilon r^3}
-  K_R^{(d)}(r).
\end{equation}
Thus, the full confined electrostatic interaction
decays exponentially, whereas its difference from
the infinite-medium reference has an algebraic tail.

\paragraph{Simultaneous suppression of Coulomb repulsion.}

The same conducting boundaries modify the ordinary
Coulomb interaction. From
Eq.~\eqref{eq:app_TM_scalar_G}, one obtains
\begin{equation}
V_C^{(d)}(q)
=
\frac{e^2}{\epsilon}g_D(q;0,0)
=
\frac{e^2}{2\epsilon q}
\tanh\left(\frac{qd}{2}\right).
\label{eq:app_TM_doublegate_Coulomb}
\end{equation}
Reflection symmetry about the electronic plane
eliminates the mixed electrostatic interaction between
an even transverse charge distribution and an odd
Rashba polarization-charge distribution.

For $qd\ll1$, the two interactions exhibit opposite
compression dependences,
\begin{align}
V_C^{(d)}(q)
&=
\frac{e^2d}{4\epsilon}
\left[1-\frac{q^2d^2}{12}
+O(q^4d^4)\right],
\\
k_F^2\delta U_R(q,0)
&=
\frac{\chi_R^2}{\epsilon d}
\left[1-\frac{qd}{2}
+O(q^2d^2)\right],
\end{align}
where $\chi_R=k_F\beta_R$.
Their long-wavelength ratio consequently satisfies
\begin{equation}
\frac{k_F^2\delta U_R(0,0)}
{V_C^{(d)}(0)}
=
\frac{4\chi_R^2}{e^2d^2}.
\end{equation}
Electromagnetic compression therefore simultaneously
enhances the cavity-induced Rashba attraction and
suppresses ordinary Coulomb repulsion.

\paragraph{Consequences for superconducting pairing.}

For $k_Fd\ll1$, using
$q^2=2k_F^2(1-\cos\varphi)$ and projecting the Coulomb
interaction onto the constant singlet and helical
triplet channels gives, to leading order,
\begin{align}
u_s^C&\simeq\frac{N_Fe^2d}{4\epsilon},
\nonumber\\
u_t^C&\simeq\frac{N_Fe^2k_F^2d^3}{48\epsilon}.
\label{eq:app_TM_Coulomb_channels}
\end{align}
The leading momentum-independent repulsion contributes
to the singlet channel but not to the odd-parity
helical channel. Consequently,
\begin{equation}
\frac{u_t^C}{u_s^C}
\simeq\frac{(k_Fd)^2}{12}.
\end{equation}

Additional electronic screening can be included through
the static RPA interaction
$V_{\rm scr}^{(d)}=V_C^{(d)}/(1+2N_FV_C^{(d)})$.
Defining $a_d=N_Fe^2d/(4\epsilon)$, the leading
screened contributions become
\begin{equation}
u_{s,\rm scr}^C\simeq\frac{a_d}{1+2a_d},
\qquad
u_{t,\rm scr}^C\simeq
\frac{a_d(k_Fd)^2}{12(1+2a_d)^2}.
\end{equation}
The asymptotic compression scalings remain
$u_s^C\propto d$ and $u_t^C\propto d^3$.

Meanwhile, the electric Rashba pairing eigenvalues
remain degenerate, with
\begin{equation}
\delta\lambda_s^R
=
\delta\lambda_t^R
\simeq\frac{N_F\chi_R^2}{2\epsilon d}.
\end{equation}
The attraction-to-repulsion ratios before additional
electronic screening are therefore
\begin{equation}
  {
\frac{\delta\lambda_R}{u_s^C}
\simeq\frac{2\chi_R^2}{e^2d^2},
\qquad
\frac{\delta\lambda_R}{u_t^C}
\simeq\frac{24\chi_R^2}{e^2k_F^2d^4}.
}
\label{eq:app_TM_triplet_compression_advantage}
\end{equation}

Thus, compression improves the ratio of the
cavity-induced Rashba attraction to the Coulomb penalty
as $d^{-2}$ for the singlet and as $d^{-4}$ for the
helical triplet. This provides a route to favoring
helical superconductivity without requiring an
enhancement of the static TM magnetic interaction.

Compression also suppresses the competition between
different angular envelopes. For $k_Fd\ll1$, the
electric pairing kernel approaches
\begin{equation}
\mathcal K(\varphi)
\simeq
\frac{\chi_R^2}{2\epsilon d}
(1+\cos\varphi).
\end{equation}
Its leading even-envelope eigenvalues are
\begin{equation}
\lambda_0\simeq\frac{N_F\chi_R^2}{2\epsilon d},
\qquad
\lambda_{\ell}=0
\quad(\ell=\pm2,\pm4,\ldots)
\end{equation}
at leading order in $k_Fd$.
Strong vertical compression therefore enhances the
leading pairing interaction while removing the
near-degeneracy of higher even angular harmonics
characteristic of strongly forward-focused scattering.

These results concern the cavity-induced correction
relative to the infinite-medium reference.
In particular, for a normalized transverse electronic
profile $w(z)$, the full static Rashba polarization
kernel at zero momentum is
\begin{equation}
K_R^{(d)}(0)
=
\frac{\beta_R^2}{\epsilon}
\left[
\int\dd z\,w(z)^2-\frac1d
\right]\geq0.
\end{equation}
The attractive boundary-induced correction does not
therefore establish a net microscopic attraction by
itself. The reference-system interactions and material
screening must also be included when determining the
actual superconducting instability.
\subsection{Complete TM magnetic response}

The magnetic interaction behaves differently under
compression.

To regularize the magnetic mode summation, we retain
the finite transverse density profile of the electron
gas and define the form factors
\begin{equation}
F_n=
\int_{-d/2}^{d/2}dz\,
w(z)\cos[k_n(z+d/2)].
\end{equation}

The complete TM magnetic exchange kernel is
\begin{equation}
U_B^{\mathrm{TM}}(q,i\nu)
=
\mu_0\mu_s^2
\sum_n
C_n^2|F_n|^2
\frac{q^2+k_n^2}
{q^2+k_n^2+\nu^2/c_m^2}.
\label{eq:app_TM_full_B}
\end{equation}

For the static response, completeness of the cosine
mode functions gives
\begin{equation}
\sum_nC_n^2|F_n|^2
=
\int dz\,w(z)^2.
\end{equation}

Consequently,
\begin{equation}
 {
U_B^{\mathrm{TM}}(q,0)
=
\mu_0\mu_s^2\int dz\,w(z)^2.
}
\label{eq:app_TM_magnetic_completeness}
\end{equation}

For a fixed electronic density profile, the complete
static TM magnetic response is independent of the mirror
separation.

Subtracting the corresponding infinite-medium result
therefore gives
\begin{equation}
 {
\delta U_B^{\mathrm{TM}}(q,0)=0.
}
\label{eq:app_TM_zero_magnetic}
\end{equation}

Although an individual fundamental TM mode exhibits
the apparent enhancement
$U_B^{(0)}\propto d^{-1}$, this enhancement does not
survive the complete transverse mode summation.

At finite Matsubara frequency, Eq.~(\ref{eq:app_TM_full_B})
can be rewritten as
\begin{align}
U_B^{\mathrm{TM}}(q,i\nu)
={}&
\mu_0\mu_s^2\sum_nC_n^2|F_n|^2
\nonumber\\
&\times
\left[
1-
\frac{\nu^2/c_m^2}
{q^2+k_n^2+\nu^2/c_m^2}
\right].
\end{align}

In the thin-layer limit, the reference-subtracted
magnetic kernel becomes
\begin{equation}
 {
\delta U_B^{\mathrm{TM}}(q,i\nu)
=
-\frac{\mu_0\mu_s^2\nu^2}
{c_m^2\kappa(e^{\kappa d}-1)}.
}
\label{eq:app_TM_dynamic_B}
\end{equation}

The different frequency dependence of
Eqs.~(\ref{eq:app_TM_final_dynamic}) and
(\ref{eq:app_TM_dynamic_B}) demonstrates explicitly
that the cavity-induced TM electric interaction remains
finite in the quasistatic limit, whereas the corresponding
magnetic correction vanishes.

This result is consistent with the distinction between
electric and magnetic confinement emphasized in
Ref.~\cite{Andolina2024}.

Equation~(\ref{eq:app_TM_zero_magnetic}) concerns the
TM contribution with the specified boundary conditions
and a fixed electronic transverse profile. It does not
constitute a general prohibition against modifying
magnetostatic interactions using magnetic materials,
other mode families, or different electromagnetic
boundary conditions. 

Note that the mechanism of favoring the helical over the singlet gap though the Zeeman term doesn't require the magnetic field to be of the same mode as the electric field. Hence it can be tuned separately even in the extreme compression regime. One can see that by simply ignoring the cross electric -magnetic term in the interaction vertex.

\subsection{Consequences for pairing}

For a circular spin-degenerate Fermi surface, the
dimensionless cavity-induced Rashba pairing strength is
\begin{equation}
\delta\lambda_R
=
N_Fk_F^2
\int_0^{2\pi}
\frac{d\theta}{2\pi}
\delta U_R(q,0)
\cos^2\left(\frac{\theta}{2}\right),
\label{eq:app_TM_lambda}
\end{equation}
where $N_F$ is the electronic density of states per spin
and
\begin{equation}
q=2k_F\left|\sin\left(\frac{\theta}{2}\right)\right|.
\end{equation}

Using Eq.~(\ref{eq:app_TM_final_static}), we obtain
\begin{equation}
 {
\delta\lambda_R
=
\frac{N_F\beta_R^2k_F^2}{\epsilon d}
\mathcal I(k_Fd),
}
\label{eq:app_TM_lambda_full}
\end{equation}
where
\begin{align}
\mathcal I(x)
={}&
\int_0^{2\pi}\frac{d\theta}{2\pi}
\frac{
2x|\sin(\theta/2)|
}{
e^{2x|\sin(\theta/2)|}-1
}
\nonumber\\
&\times
\cos^2\left(\frac{\theta}{2}\right).
\end{align}

The limiting behavior is
\begin{equation}
\mathcal I(x)
\simeq
\begin{cases}
\displaystyle
\frac12,
&x\ll1,
\\[6pt]
\displaystyle
\frac{\pi}{6x},
&x\gg1.
\end{cases}
\end{equation}

It follows that
\begin{equation}
 {
\delta\lambda_R
\simeq
\begin{cases}
\displaystyle
\frac{N_F\beta_R^2k_F^2}{2\epsilon d},
&k_Fd\ll1,
\\[10pt]
\displaystyle
\frac{\pi N_F\beta_R^2k_F}{6\epsilon d^2},
&k_Fd\gg1.
\end{cases}
}
\label{eq:app_TM_pairing_scaling}
\end{equation}

The crossover between the $d^{-2}$ and $d^{-1}$
compression regimes originates from the simultaneous
enhancement of the interaction amplitude and its
momentum-space range.

We next examine the pairing symmetry selected by the
electric interaction. Defining
\begin{equation}
h_{\bm k}
=
\hat k_y s_x-\hat k_xs_y,
\end{equation}
the Rashba vertex on the Fermi surface is
\begin{equation}
R_{\bm k,\bm k'}
=
\frac{k_F}{2}(h_{\bm k}+h_{\bm k'}).
\end{equation}

The Pauli algebra gives
\begin{equation}
R_{\bm k,\bm k'}^2
=
k_F^2\cos^2\left(\frac{\theta}{2}\right)\bm I
\end{equation}
and
\begin{equation}
R_{\bm k,\bm k'}
h_{\bm k'}
R_{\bm k,\bm k'}
=
k_F^2\cos^2\left(\frac{\theta}{2}\right)
h_{\bm k}.
\end{equation}

Consequently, the electric interaction generates identical
projected pairing kernels for the spin-singlet gap
\begin{equation}
\hat\Delta_s(\bm k)
=
\Delta_s is_y
\end{equation}
and the helical triplet gap
\begin{equation}
\hat\Delta_h(\bm k)
=
\Delta_hh_{\bm k}is_y.
\end{equation}

In particular,
\begin{equation}
 {
\delta\lambda_s^R
=
\delta\lambda_h^R
=
\delta\lambda_R.
}
\label{eq:app_TM_pairing_degeneracy}
\end{equation}

The degeneracy therefore survives both the complete TM
mode summation and the quasistatic limit within the
circular Fermi-surface projection.

The bare magnetic exchange favors the helical channel
relative to the singlet channel. However,
Eq.~(\ref{eq:app_TM_zero_magnetic}) establishes that the
complete static TM magnetic interaction does not acquire
an additional splitting upon vertical compression.

Selection of the helical state may instead originate
from the different Coulomb contributions to the singlet
and triplet channels, a separately engineered magnetic
environment, or dynamical effects beyond the static
approximation.

\FloatBarrier
\bibliography{quantum_rashba_refs,quantum_rashba_accessibility_refs}
\end{document}